\pdfoutput=1
\documentclass[journal]{IEEEtran}

\usepackage{cite}
\usepackage{graphicx}
\usepackage[caption=false,font=footnotesize]{subfig}
\usepackage{amsmath,amssymb,amsfonts}
\usepackage{booktabs}
\usepackage{xcolor}
\usepackage{textcomp}
\usepackage[hidelinks]{hyperref}
\usepackage{placeins}

\begin{document}

\title{From Maxwell to Digital Twins: A Physics-Based Framework for Future AI-Native Wireless Communications}

\author{Qi~Qu$^{1}$, Qiang~Liu$^{2}$, Kengmin~Lin$^{3}$, Yuru~Zhang$^{2}$, Richard~Newcombe$^{1}$, Ahmed~Alkhateeb$^{3}$%
\thanks{$^{1}$Meta Reality Lab Research, Redmond, WA, USA (e-mail: \mbox{qqu@meta.com}; \mbox{newcombe@meta.com}).}%
\thanks{$^{2}$School of Computing, University of Nebraska--Lincoln, Lincoln, NE, USA (e-mail: \mbox{qiang.liu@unl.edu}; \mbox{yzhang176@huskers.unl.edu}).}%
\thanks{$^{3}$School of Electrical, Computer and Energy Engineering, Arizona State University, Tempe, AZ, USA (e-mail: \mbox{kengminl@asu.edu}; \mbox{alkhateeb@asu.edu}).}}

\maketitle

\begin{abstract}
Wireless digital twins are emerging as a critical technology for next-generation communications. Constructing these twins is challenging because it requires modeling not only environmental geometry, but also complex electromagnetic (EM) properties and interactions. Rooted in classical EM theory, our study shows that accurate wireless digital twin construction depends on properly representing and learning essential intrinsic scene parameters—geometry, material properties, and propagation mechanisms—embedded in the PDE structure of Maxwell’s equations. We propose a neural methodology that leverages deep learning to learn the underlying physics directly from data, achieving high-quality reconstruction and robust generalization across changing environments. Most importantly, we demonstrate that neural models can be guided by physical laws while remaining data-driven, revealing a strong and actionable connection between physics and AI for future AI-native wireless communications that more faithfully sense, understand, and interact with the physical world.
\end{abstract}


\section{Introduction}\label{sec1}

Wireless digital twins are emerging as a critical enabling technology for next-generation communication systems \cite{Alkhateeb2023b, Khan2022}. Digital twins of wireless environments can support network planning, design, and operation in both offline and online settings. Offline, they enable cost-effective, site-specific synthetic data generation for training/benchmarking ML models (e.g., beam prediction \cite{Jiang2023c}, channel compression \cite{Luo2025b}, and localization \cite{Morais2024a}) and provide a safe, scalable sandbox for reinforcement/active learning and optimization tasks that would be expensive or impractical to perform through real-world measurements (e.g., codebook learning or compressive sensing design under hardware constraints \cite{Luo2024b}). Online, when integrated in-the-loop with the physical network, digital twins can provide real-time priors—such as dominant channel subspaces or most promising NLOS beams—to reduce estimation/feedback \cite{Jiang2023c},\cite{Luo2025b}, and beam-training overhead, and to guide decisions like spectrum sharing \cite{Alikhani2024d}. Overall, they help reduce measurement cost and complexity while improving decision-making across link- and network-level tasks, making digital twins a foundational capability for 6G and beyond—where networks must sense, predict, and adapt to the physical world with unprecedented intelligence and efficiency.

Constructing accurate wireless digital twins, however, presents fundamental challenges that go beyond traditional channel modeling approaches. Unlike conventional statistical or empirical models, digital twins must capture not only the environment geometry but also the complex electromagnetic (EM) material properties and the intricate EM interaction effects that govern radio wave propagation. The challenge is further compounded by the need to model dynamic environments where objects may move or change, requiring the digital twin to generalize beyond the specific training configuration. This motivates the need for novel approaches that can efficiently learn and represent the underlying physics of electromagnetic propagation while operating with practical constraints on data availability and environment dynamics.

A defining feature of future-generation wireless systems is their integration of advanced computer vision technologies, which fundamentally distinguish them from conventional platforms. These future generation devices/platforms (e.g., AR/VR wearables, autonomous vehicles, and robots) will be able to have access to rich scene geometry information and to determine their precise 6DoF positions in real time, allowing for accurate environment contextual awareness. Additionally, these connected devices will result in the continuous collection of vast amounts of crowd-sourced wireless channel samples, as packets exchanged between access points and devices inherently capture valuable information about the environment.  These large number of wireless channel samples, tagged with 6DoF positions, provide unprecedented opportunities for reconstructing and modeling the wireless environment, supporting robust digital twin construction and enabling new applications in communication, sensing, and network optimization.

In this article, leveraging these features, we investigate how to accurately construct wireless digital twins with a physics ground. More specifically, we develop a physics-based framework that connects Maxwell’s equations to a tractable set of intrinsic scene parameters—geometry, EM material response, and multi-bounce propagation—by leveraging the Green’s-function integral form and its multi-interaction expansion, yielding a simplified but physically meaningful blueprint for wireless digital-twin construction. Building on this mapping, we propose a scalable neural digital-twin architecture that represents the environment with abstract scene tokens derived from 3D point cloud, and uses a receiver-centric transformer decoder to efficiently learn the multi-bounce interactions that govern the observed channel. Finally, through realistic indoor simulations with dynamic object changes and sparse measurements, we demonstrate strong reconstruction performance and generalization, and provide interpretability evidence via attention patterns that align with physically plausible interaction regions. This provides a solid foundation for practical deployment of wireless digital twins in future communication systems.

While recent state-of-the-art work in wireless channel modeling and digital twins have made significant progress, existing methods primarily focus on fitting measurement data and/or optimizing neural network without incorporating the underlying physics. For example, models such as C-GRBFNet \cite{xiao2022cgrbfnet}, RayProNet \cite{Raypronet}, and NeRF2 \cite{zhao2023nerf2} leverage NNs to approximate channel responses by mainly treating the problem as a black-box regression task, lacking understanding of the physical world. Other recent studies explore the integration of ray-tracing with NNs. For example, \cite{orekondy2023winert} proposed a neural surrogate to model wireless EM propagation effects and \cite{hoydis2024learning} leveraged differentiable ray-tracing to calibrate the material EM properties. While these studies showed promising results, they require per-path channel information (e.g., gain and delay) that may be expensive or even infeasible to collect in real-world deployments and are mainly valid for static environments as they do not handle environment changes. In contrast, our framework is fundamentally physics-aware and makes explicit integration of physics into the neural architecture enabling more robust generalization, interpretability, and adaptability to changing environments, setting our approach apart from prior purely data-driven or black-box neural models.

In the next sections, we first discuss the theoretical roots and connect them to the EM field reconstruction problem. We then present the system framework and neural approach followed by results and conclusion. 

\section{The Theoretical Root of EM Field Reconstruction}\label{sec3}
\subsection{What does physics tell us}
To reconstruct the underlying EM field, the best way is through physics. Maxwell's equations are fundamental partial differential equations (PDE) that govern the behavior of electromagnetic fields (EM). They describe how electric (E) fields and magnetic (B) fields are generated and interact with the transmitter/receiver and the environment. In differential form, they can be written as follows \cite{jackson1998classical}:
\begin{itemize}
    \item Gauss’s law for electricity: $\nabla \cdot \mathbf{E} = \frac{\rho}{\epsilon_0}$
    \item Gauss’s law for magnetism: $\nabla \cdot \mathbf{B} = 0$
    \item Faraday’s law: $\nabla \times \mathbf{E} = -\frac{\partial \mathbf{B}}{\partial t}$
    \item Ampère–Maxwell law: $\nabla \times \mathbf{B} = \mu_0 \left( \mathbf{J} + \epsilon_0 \frac{\partial \mathbf{E}}{\partial t} \right)$
\end{itemize}

In these equations, $\rho$ the electric charge density, $\textbf{J}$ the current density, $\epsilon_0$ the vacuum permittivity, and $\mu_0$ the vacuum permeability. These equations link spatial derivatives ($\nabla \cdot, \nabla \times$) and time derivatives $\frac{\partial}{\partial t}$, meaning they intrinsically tie geometry, material properties, and temporal changes of the environment together. Therefore, physics tells us that the invisible EM field must obey Maxwell's equations, which encode: 1) The PDE structure: spatial derivatives, time derivatives, and coupling between E and H fields; 2) The scene constraints: geometry, material properties, and Tx/Rx locations.

To be physically consistent, any reconstruction must respect the structure of Maxwell’s equations - not just fitting measurements arbitrarily. This means ensuring the reconstruction respect 

\begin{itemize}
    \item Wave equation structure: the Helmholtz operator that governs propagation
    \item Material interaction: discontinuities and interactions at interfaces.
    \item Causality: fields cannot appear arbitrarily from the source without a propagation mechanism.
\end{itemize}

For radio wave propagation, we usually set boundary conditions (BCs) (field behavior on object surfaces) and initial conditions (ICs) (field configuration at a starting time). The transmitter defines the ICs and the scene representation (geometry and materials) indirectly provides BCs. The uniqueness theorem says that if the PDEs, BCs, and ICs are specified, the field everywhere is uniquely determined \cite{jackson1998classical}. 

Now, our reconstruction task is performed by exploiting a large amount of crowd-sourced wireless samples between access points and devices. A given Rx measurement is just a point sample (amplitude/phase) of the final solution to Maxwell's equations for this particular scene. Reconstruction is feasible by using these samples since the forward solution of Maxwell's equations for a fixed scene is unique and the field is continuous, hence the reconstruction target is well-defined. Also, the equations (curl/div equations), BCs and ICs limit the complexity of the field and define its spatial correlation structure. If we sample densely enough and the model enforces some smoothness, we can easily interpolate/extrapolate to unseen Rx positions. So, conceptually, a naive NN model can learn an implicit representation of the unique Maxwell solution for the scene without knowing the scene explicitly, and the model needs to absorb the hidden boundary conditions into its parameters. However, this approach has two significant drawbacks - 1) prohibitively high sample density due to short radio wavelength; 2) poor generalization. 

One natural question follows - can we learn the PDEs structure directly so it can provide good reconstruction as well as good generalization?  

\subsection{Why direct learning is not possible}
If we had an exact 3D mesh of every object in the scene, accurate material EM parameters (e.g., permittivity, conductivity), and a fixed/known transmitter position and waveform, we could, in principle, explicitly learn the PDE structure and predict the field everywhere. However, in real-world, this faces challenges:
\begin{itemize}
    \item Speed: Full-wave EM solvers are computationally heavy, especially for large scenes.
    \item Coverage: Maxwell’s PDEs apply everywhere, but real-world computation often requires domain truncation and absorbing boundaries.
    \item Geometry fidelity: this usually requires clean and watertight meshes, and it is impossible or too expensive to acquire in reality. 
    \item Material knowledge: we usually do not know exact EM properties for every surface.
\end{itemize}

This makes direct PDE-learning approaches often impractical outside of small controlled environments. This motivates approximate methods that retain the essential physics of Maxwell’s equations but are computationally tractable and can operate with less detailed scene knowledge.

\section{How Can We Do This in Practice}\label{sec4}
\subsection{How to approximate Maxwell's equations}
Starting from Maxwell's equations, under time-harmonic fields, the E-field satisfies the vector Helmholtz equation \cite{jackson1998classical}:
\begin{equation}
\nabla^2 E(\mathbf{r}) + k_0^2 E(\mathbf{r}) = -j\omega \mu_0 J(\mathbf{r}),
\end{equation}
where $E(r)$ is the E-field at position $r$, $J(r)$ is the source current density, $k_0$ is the free-space wavenumber and $\mu_0$ is the permeability of free space. This PDE governs how fields propagate from sources. To solve it, the Green's function \cite{jackson1998classical}, \cite{arfken2013mathematical} is introduced as the field produced by a point source at $r'$:
\begin{equation}
\nabla^2 G(\mathbf{r}, \mathbf{r}') + k_0^2 G(\mathbf{r}, \mathbf{r}') = -\delta(\mathbf{r} - \mathbf{r}')
\end{equation}
where $G(r,r')$ acts like the impulse response of space to tell how a disturbance at $r'$ affects the field at $r$. 

Now, by convolving sources with the Green's function, we can obtain the integral representation of the field:
\begin{equation}
E(\mathbf{r}) = \int G(\mathbf{r}, \mathbf{r}')\, J(\mathbf{r}')\, d\mathbf{r}'
\end{equation}

Here, the E-field everywhere can be expressed as a superposition of Green's function responses from all source points. In realistic environments, fields not only come from source but also interact with the scene environment (walls, objects, etc). The interactions can be modeled by a scattering potential $\chi(r)$, and we can modify the integration equation as below
\begin{equation}
    E(\mathbf{r}) = E_{\text{inc}}(\mathbf{r}) + k_0^2 \int G(\mathbf{r}, \mathbf{r}')\, \chi(\mathbf{r}')\, E(\mathbf{r}')\, d\mathbf{r}'
\end{equation}
where $E_{inc}(r)$ is the direct field from the transmitter (LOS). This equation is recursive and to make it tractable, we can expand it as a Neumann series:
\begin{equation}\label{sumofbounces}
    E(\mathbf{r}) = E^{(0)}(\mathbf{r}) + E^{(1)}(\mathbf{r}) + E^{(2)}(\mathbf{r}) + \cdots
\end{equation}
where $E^{(0)}(\mathbf{r}) = E_{\text{inc}}(\mathbf{r})$, $E^{(1)}(\mathbf{r}) = k_0^2 \int G(\mathbf{r}, \mathbf{r}')\, \chi(\mathbf{r}')\, E^{(0)}(\mathbf{r}')\, d\mathbf{r}'$ represents a single bounce interaction, and so on. Each successive term represents an interaction of the wave with the environment. The specific type of interaction is determined by $\chi(r)$. For example, smooth surfaces yield specular reflection, rough surfaces cause diffuse scattering and edges lead to diffraction. 

The approximation via Green's function highlights that we may not need to solve the full PDEs for a given scene! Instead, it may be sufficient to capture the key physics by identifying and modeling propagation cues that approximate terms in equation(\ref{sumofbounces}). More specifically, by reformulating Maxwell’s PDE into its integral form via the Green’s function, and then applying an iterative series approximation, we can interpret the received field as a summation of contributions: the direct line-of-sight (LOS) component and successive interactions with the environment (reflections, scattering, diffraction) - first-order bounces, second-order bounces, and so on, as in equation(\ref{sumofbounces}). This provides a much simplified framework for EM field reconstruction. 

\subsection{The roles of scene parameters in physics ground}
During reconstruction, if the scene is partially known, we are solving an inverse boundary reconstruction problem, and uniqueness is no longer guaranteed without extra constraints. The mitigation is to have a highly dense sample training dataset - which is highly prohibitive to obtain. Also, physics-informed learning for Maxwell equations can take multiple forms. A “hard-constraint” approach—e.g., adding Maxwell/Helmholtz residual losses, explicit boundary-condition penalties, energy conservation constraints, or reciprocity constraints—typically requires either dense field supervision or accurate access to the PDE coefficients, boundary geometry, and material parameters at high fidelity. In realistic wireless digital-twin settings, these ingredients are incomplete and noisy (geometry is partial/approximate, materials are unknown, and measurements are sparse samples of the final solution), making strict residual enforcement not only expensive but also potentially brittle (e.g., tuned to a specific scene, or encourage overfitting to the assumed modeling approximations). Our objective is therefore to retain the essential electromagnetic structure while keeping the learning problem simple and scalable under practical sensing constraints.

\begin{figure}[!tb]
  \centering
  \includegraphics[width=\columnwidth]{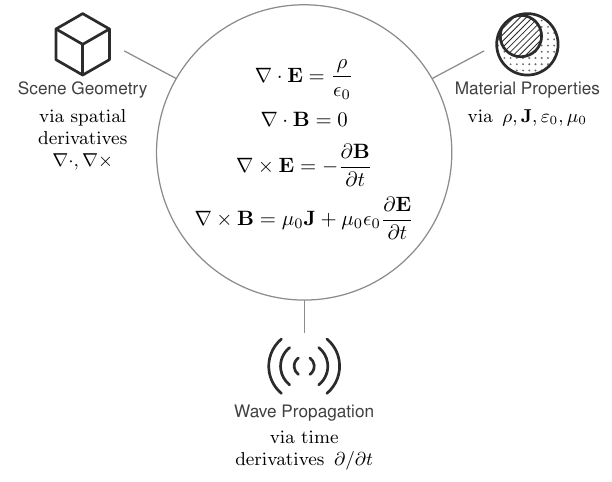}
  \caption{Illustration on the relationship between scene parameters and Maxwell’s partial differential equations. This depicts how the three categories of scene parameters correspond to specific structures in Maxwell equations that govern the electromagnetic field.}
\label{fig:physical_ground}
\end{figure}

Physics tells us invisible EM field must obey Maxwell’s equations which encode - \textit{PDE structure} (spatial derivatives, time derivatives, and coupling between fields), and \textit{scene parameters} (geometry, material properties, and wave propagation behaviors). However, those scene parameters are also \textit{intrinsic}. We can say that the scene geometry is captured via spatial derivatives ($\nabla \cdot$, $\nabla \times $), material property is captured via ($\rho$, $\mathbf{J}$, $\epsilon_0$, $\mu_0$), and wave propagation is captured via time derivative ($\partial /{\partial t}$) together with the simplified framework in equation(\ref{sumofbounces}) via multi-bounce interactions. This relation is captured in Fig.~\ref{fig:physical_ground}. 

Concretely, as discussed above, the received field can be viewed as a superposition of the LOS component and successive interaction terms whose form is governed by geometry, material properties, and propagation mechanisms. Our “physics integration” therefore focuses on representing and learning these intrinsic scene parameters rather than enforcing PDE residuals explicitly. Thus, to meet our two-fold goals: 1) good reconstruction quality; and 2) good generalization when scene changes; the scene parameters are crucial. Apparently, we need a neural model architecture that is capable of representing and/or learning scene geometry, material properties and radio propagation mechanisms to meet our goals. The key thing is how to represent those extra constraints and how to integrate the representations into a NN model.

The good thing is, we may know a scene's geometry to some extent based on computer vision subsystems - we may know its full 3D geometry map (watertight), or we know some abstract geometry insights (e.g. key points from point clouds). For the EM material map, we usually do not have access, but it can be captured via learnable embeddings. For the multi-bounce radio propagation mechanisms, it is harder, but based on the simplified framework as in equation(\ref{sumofbounces}), we can achieve it by leveraging ray tracing to explicitly model the interactions as in \cite{shuaifeng} or using attention-based message passing over scene tokens to model it implicitly as in what follows next, where we structure the prediction around physically meaningful propagation contributions—yielding a simpler, more practical, and more adaptable route to physics-grounded wireless digital twins.

\section{System Framework Details}
Although so far we discuss the problem from the perspective of EM field reconstruction, in practical wireless systems the most direct and ubiquitous observable is the channel response (e.g., CSI/CFR/CIR). The channel can be viewed as the measurement of the underlying Maxwell solution through the transmitter waveform and the antenna/hardware response, evaluated at specific transmitter/receiver poses. Therefore, a digital twin that can accurately predict the channel across new 6DoF queries is, in effect, capturing the underlying EM behavior of the scene that matters for communications.

For this reason, we evaluate our framework through channel response prediction rather than attempting to recover the full continuous field everywhere. This choice aligns with both the available supervision (crowd-sourced channel samples mentioned below) and downstream system needs (beam management, link adaptation, sensing priors, etc.). Importantly, the physics grounding discussed in \nameref{sec3} still applies: the same scene parameters—geometry, materials, and propagation mechanisms—govern the underlying field and thus determine the observed channel.

Digital twin aims to construct a digital replica that approximates the real-world communication system and its propagation environment. In general, the (instantaneous) communication channel can be expressed as a function of the environment and the device/hardware characteristics. Following this view, we can write the real-world channel in the abstract form
\begin{equation}
\mathcal{H} = g(\mathcal{E}, \mathcal{D})
\end{equation}
where $\mathcal{E}$ denotes the communication environment, including the environment geometry and EM properties; $g(\cdot)$ denotes the EM propagation law, and $\mathcal{D}$ denotes the device hardware characteristics (e.g., antenna patterns and RF front-end effects). The goal of a wireless digital twin is to build a learnable approximation of this mapping such that it can accurately predict $\mathcal{H}$ for new transmitter/receiver configurations. In this work, we assume $\mathcal{D}$ is known. 

In our framework, this approximation is physics-grounded rather than treating it as a black-box regressor. More specifically, we explicitly embed electromagnetic structure from \nameref{sec3} by representing and learning the essential Maxwell-intrinsic scene parameters—geometry, material response, and multi-bounce propagation mechanisms. Concretely, the digital twin approximates 
$\mathcal{H} = g(\mathcal{E}, \mathcal{D})$ by learning reusable representations of material/interaction effects based on a geometry abstraction, consistent with the Green’s-function/Neumann-series interpretation. 

Our framework assumes access to two key inputs: (i) a 3D geometry model of the scene and (ii) a large set of world-locked, 6DoF-tagged wireless samples at the server. Building upon this system, we propose a next-generation wireless platform employing a cross-disciplinary methodology. In particular, the wireless platform integrates always-on machine perception and real-time SLAM subsystems. Below, we briefly outline the justifications for each assumption (more details can be found in \cite{shuaifeng}). While we recognize that this wireless platform is not immediately viable for commercial deployment, it represents a feasible direction as the industry evolves and foundational technologies mature over time.

\textit{First}, many emerging devices (AR/MR wearables, robots, self-driving cars, drones) already provide accurate real-time 6DoF pose via visual–inertial SLAM, enabling consistent world coordinates for both geometry and wireless measurements. \textit{Second}, recent advances in 3D reconstruction and scene capture in computer vision, together with increasingly capable on-device perception, make it feasible for future platforms to build and maintain such maps in (near) real time with shared access across devices and servers. Importantly, the geometry does not need perfect instance-level parsing of every object: objects can be segmented contextually (e.g., grouping small items with a tabletop) to reduce computation and communication overhead while preserving the geometry needed for propagation modeling. \textit{Finally}, when a device connects to an AP, packets are continuously exchanged, enabling routine estimation of wireless channel samples (e.g., CSI) from pilots/preambles (or data-aided methods). While traditionally used only for coherent communication, these channel samples also encode information about the surrounding environment. As many devices connect and move through the scene over time, the system naturally accumulates a large and diverse set of channel samples with 6DoF tags.

\section{Abstract Geometry Representation with Attention}\label{sec6}
As discussed, a physics-grounded approach can use watertight 3D mesh representations and learnable EM material properties plus ray tracing to provide excellent reconstruction performance with clear electromagnetic principles as shown in \cite{shuaifeng}. However, in reality, 3D watertight mesh is expensive to obtain, ray tracing imposes inherent limitations \cite{Raypronet} and clear explicit electromagnetic principles may not fully capture the wave propagation behaviors due to mathematical abstraction. It is natural to ask how to relax those requirements and overcome the ray tracing limitations. To this end, we can encode the geometry and implicit material properties of the environment as abstract latent features, and use attention to learn how signals propagate through these latent structures of a scene.

One can start from \textit{point clouds} - widely available from computer vision subsystems - as the geometric source. A geometric backbone network (e.g., VoxelNet \cite{voxelnet}, PointNet++ \cite{pointnet++}, or Point Transformer \cite{wu2024ptv3}) processes the raw point cloud into a structured set of scene points with latent feature vectors. Each scene point (e.g., a downsampled point from original point cloud or a voxel/grid) is assigned an embedding that encodes both local properties (surface shape, orientation, and density) and global context (layout and relative position). These embeddings provide an abstract yet information-rich representation of the scene’s geometry, serving as a compact surrogate for explicit 3D surfaces. 

EM material information can be represented as learnable features. Instead of capturing the EM material property of many interaction points on surfaces then perform interpolation \cite{shuaifeng}, we can assign each scene point a learnable material embedding which is optimized jointly with the rest of the model. Alternatively, these learnable embeddings can also be implicitly learned by the geometry backbone networks when trained end-to-end, without assigning an explicit vector per point. 

With the above, the transformer’s attention mechanism can act as a differentiable physical graph to learn propagation relationships among these scene points, the transmitter token, and the receiver token. Attention computes data-dependent connectivity among them: each token “decides” which other tokens are relevant for predicting the receiver response, mimicking how electromagnetic energy interacts and transfers across space. Through multi-head attention, the network learns a set of relational filters that represent different propagation behaviors - direct, reflected, or scattered interactions - without being explicitly told where they occur. 

In the context of attention structure, the design choices vary in a wide space with different tradeoffs between expressiveness, physical interpretability and computation efficiency. We briefly explain these tradeoffs here. If we choose the encoder architecture, the Tx, Rx, and all $K$ scene-point tokens jointly perform self-attention, so information can propagate freely among all tokens across layers. This makes it a physically rich, fully differentiable message-passing view that can implicitly represent multi-bounce propagation and highlight the propagation order as well, but it incurs quadratic cost $O(K^2)$ in the number of tokens. Given this cost, we primarily adopt a decoder-style design that focuses computation on the receiver and its most relevant scene interactions.

The decoder formulation offers a more efficient alternative. Here, the Rx token serves as the query, while the Tx and scene point tokens are used as keys and values. The cross-attention operation learns which parts of the scene (tokens) contribute to the signal observed at the receiver. This structure focuses computation on physically relevant relations - how each scene point or the Tx affects the Rx - rather than on all pairwise interactions. Therefore, the decoder imposes structural limitations where it loses explicit access to interaction order, but it is still able to capture multi-bounce and interaction behaviors. 

To further improve performance for both encoder-based and decoder-based models, one can introduce \textit{precomputed relational cues} that encode physically plausible connections. One simple way is to use LOS visibility masks. For Tx token, we can indicate which other tokens (incl. Rx) are visible, and same for the Rx token. This mask constrains attention to only physically viable tokens to Tx and Rx without considering intermediate bounces. To handle higher order bounces, visibility between Tx-visible tokens and Rx-visible tokens can be cross-referenced to construct a set of feasible intermediate nodes. These precomputed structures preserve the interaction positions and feasible path topology, allowing both the encoder and decoder to capture multi-bounce and interaction localization more accurately. 

\begin{figure*}[!t]
  \centering
  \includegraphics[width=\textwidth]{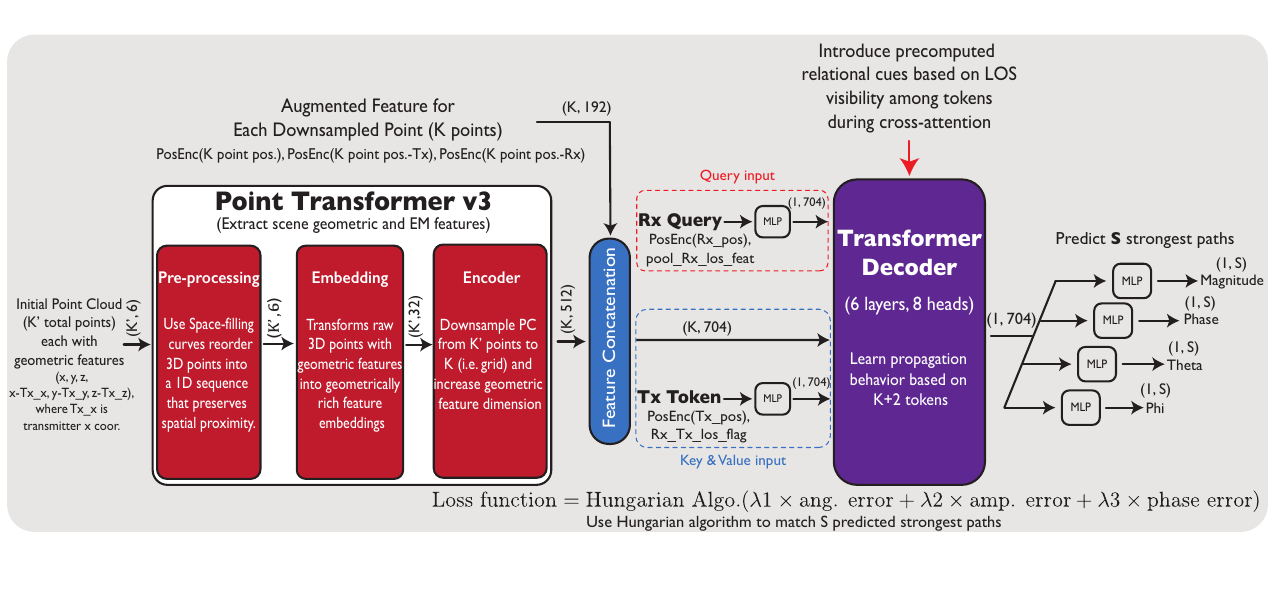}
  \caption{Architecture of the proposed decoder-based neural network (NN). The model is organized in two stages: scene latent feature representation with K + 2 tokens, and propagation behavior learning among tokens via an attention-based decoder.}
\label{fig:B1}
\end{figure*}

In the results presented, we adopted a decoder-based NN architecture as shown in Fig. ~\ref{fig:B1}.  First, the raw point cloud of a scene is fed into the Point Transformer where the abstract geometry features are extracted for $K$ down-sampled scene points, each of which represents a virtual 3D cubic grid with a fixed size. The feature of each grid is then augmented by concatenating its geometric relation to both Tx and Rx, which are all positionally encoded as in \cite{shuaifeng}. These $K$ grid tokens are fed into the transformer decoder together with a Tx token which encodes Tx geometric position and a Tx/Rx LOS flag indicating if a LOS path exists between Tx and Rx. The query is constructed by concatenating the Rx geometric information and an average-pooled feature vector from all Rx LOS visible tokens from the $K$ grid tokens. The pooled feature represents an abstract scene geometry by looking from the receiver position. In order to provide more information to the decoder, we also use the precomputed relational cues where we mask the Tx-visible grid tokens and Rx-visible grid tokens. At the output of the decoder, the row vector corresponding to Rx token is sent to a prediction head which predicts the channel response at any Rx positions. In this work, we let the model predict the strongest $S=$ 3 AoAs - arrival angular angle (azimuth/elevation) and complex response of each AoA. In the training, we employ Hungarian algorithm to match the predicted $S$ strongest AoAs to ground truth. The loss function is shown in in Fig. ~\ref{fig:B1} where we consider a weighted average of losses across spatial angle, channel response amplitude and phase, across the $S$ AoAs. It is worth noting that we can easily change this to other channel metrics such as channel impulse response or channel frequency response.

For a given scene, the backbone network (Point Transformer in this implementation) attempts to provides an accurate scene representation. This representation ($K$ tokens) together with the Tx/Rx tokens form the latent representation of the whole scene. Then, given this abstract scene representation, the transformer decoder attempts to learn how the radio wave should propagate through the 3D scene based on EM physics (e.g., reflection, deflection, scattering). Apparently, to make this architecture work well, we should train it with a large amount of scenes, so that it can learn the propagation physics from different scene representations. Hence, after the model is trained, it \textit{automatically} can handle scene changes. This is very different compared to the prior model \cite{shuaifeng} where we train the model in a static scene, and exploit ray tracing to adapt to scene changes.  

\begin{figure*}[!t]
  \centering
  \includegraphics[width=0.7\textwidth]{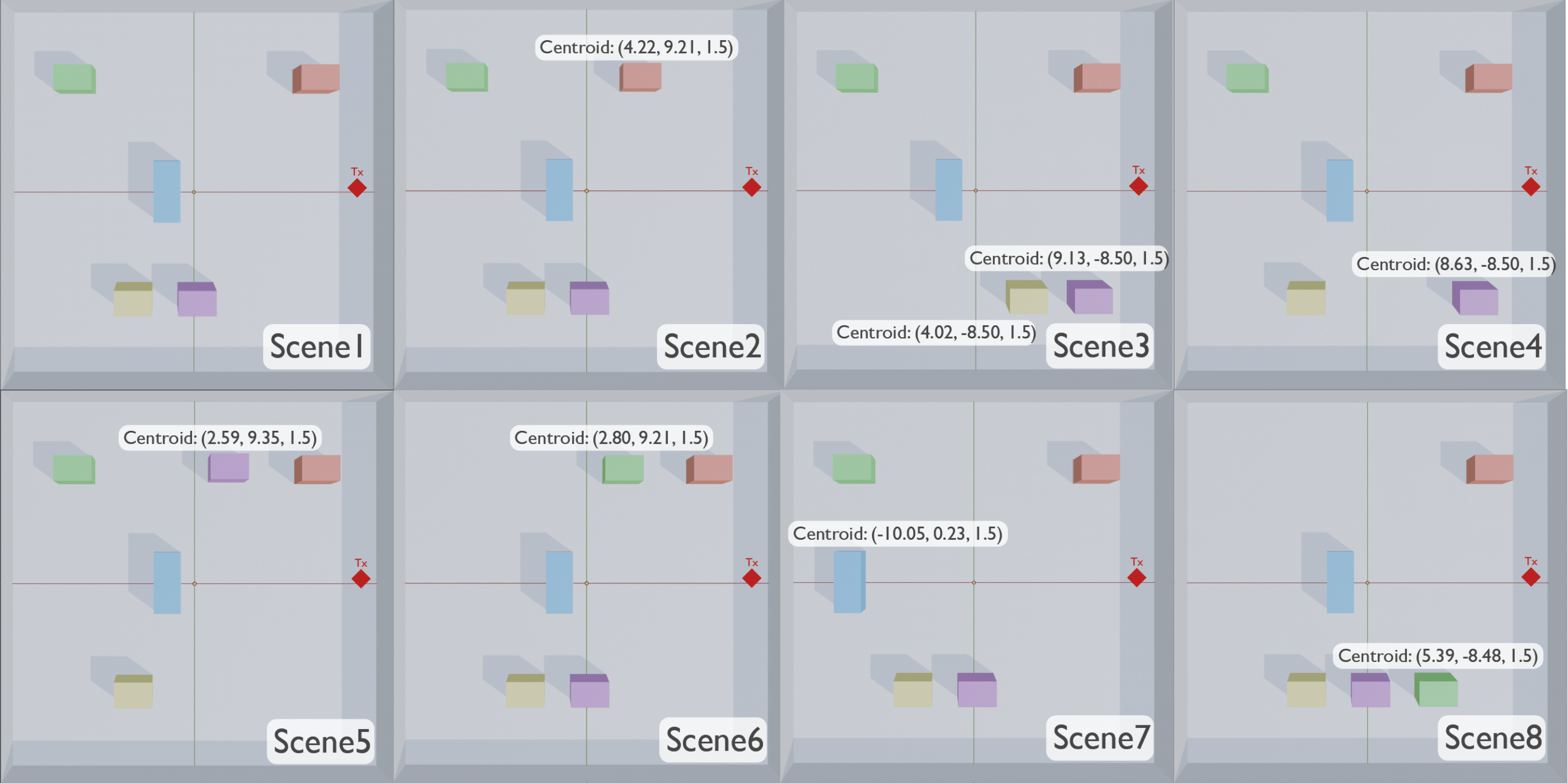}
  \caption{The eight indoor scenes used for multi-scene training of the proposed model. Scene~1 (top-left) serves as the reference layout. Scenes~2--8 introduce systematic variations in the positions and orientations of objects within the same room. Each panel shows a top-down view of the corresponding scene.}
\label{fig:B2}
\end{figure*}

\subsection{System level considerations}
In this section, we provide discussions on several important system level considerations - computation cost, imperfect inputs, physics-consistent synthetic supervision, and adaptation to more than one frequency band. 

Computational complexity is crucial for the wireless digital twin to support (near) realtime applications. In our simulation, we used Quadro RTX 6000. Without on-purpose code optimization, we capture the compute cost in Table ~\ref{tab:computational_cost}. Since the Point Transformer backbone does not necessarily need to run for every Rx position as long as the scene does not change much, we also show results without Point Transformer. Among all these numbers, the most important is the inference time, which is 1.7713 ms. Considering a low-mobility scenario with 1.5 m/s walking speed and 2.4 GHz carrier frequency, the channel coherence time is roughly 35 ms. Therefore, our simulation inference time is reasonable for near realtime applications. However, in future real-world deployments, we anticipate that the server can employ much more powerful specialized computing hardware that is a magnitude faster than RTX 6000, hence, computation will not limit the model.

\begin{table}[!t]
    \centering
    \caption{Computational cost per receiver (Rx) location, measured on an Nvidia Quadro RTX 6000 GPU without any code-level optimization. The table reports total memory footprint, total floating-point operations (FLOPs), and inference runtime for the full pipeline, together with memory and FLOPs when the Point Transformer geometry backbone is excluded.}
    \label{tab:computational_cost}
    \begin{tabular}{lc}
        \toprule
        \textbf{Metric} & \textbf{Value} \\
        \midrule
        Total memory & 283,929 KB \\
        Total FLOPs & 83.12 GFLOPs \\
        Memory with Point Transformer removed & 132,958 KB \\
        FLOPs with Point Transformer removed & 9.88 GFLOPs \\
        Total inference time (runtime) & 1.7713 ms \\
        \bottomrule
    \end{tabular}
\end{table}

Real-world perception inputs are imperfect, including point-cloud jitter/quantization, uneven sampling density, outliers, occlusions/missing regions, and small SLAM registration drift. Our pipeline is tolerant to many of these effects for two reasons. First, the point cloud is converted into downsampled voxel/grid tokens, which effectively acts as a low-pass geometric filter: fine-grained sensor noise and isolated spurious points tend to be averaged out when features are pooled over local spatial bins. Second, the geometric backbone (e.g., Point Transformer) performs neighborhood aggregation, producing features that are stable under small perturbations, moderate sparsity, and local dropout because each token summarizes information from a local region rather than relying on individual points. Finally, the receiver-centric transformer decoder concentrates computation on the subset of scene tokens that most influence the Rx prediction, so noisy or irrelevant regions are naturally down-weighted through attention. In real system, robustness can be further improved with lightweight additions commonly used in practice—simple point-cloud filtering, noise/dropout/occlusion augmentations during training, and (when available) confidence- or visibility-based masking—without changing the core model design.

\begin{figure*}[!t]
  \centering
  \includegraphics[width=0.75\textwidth]{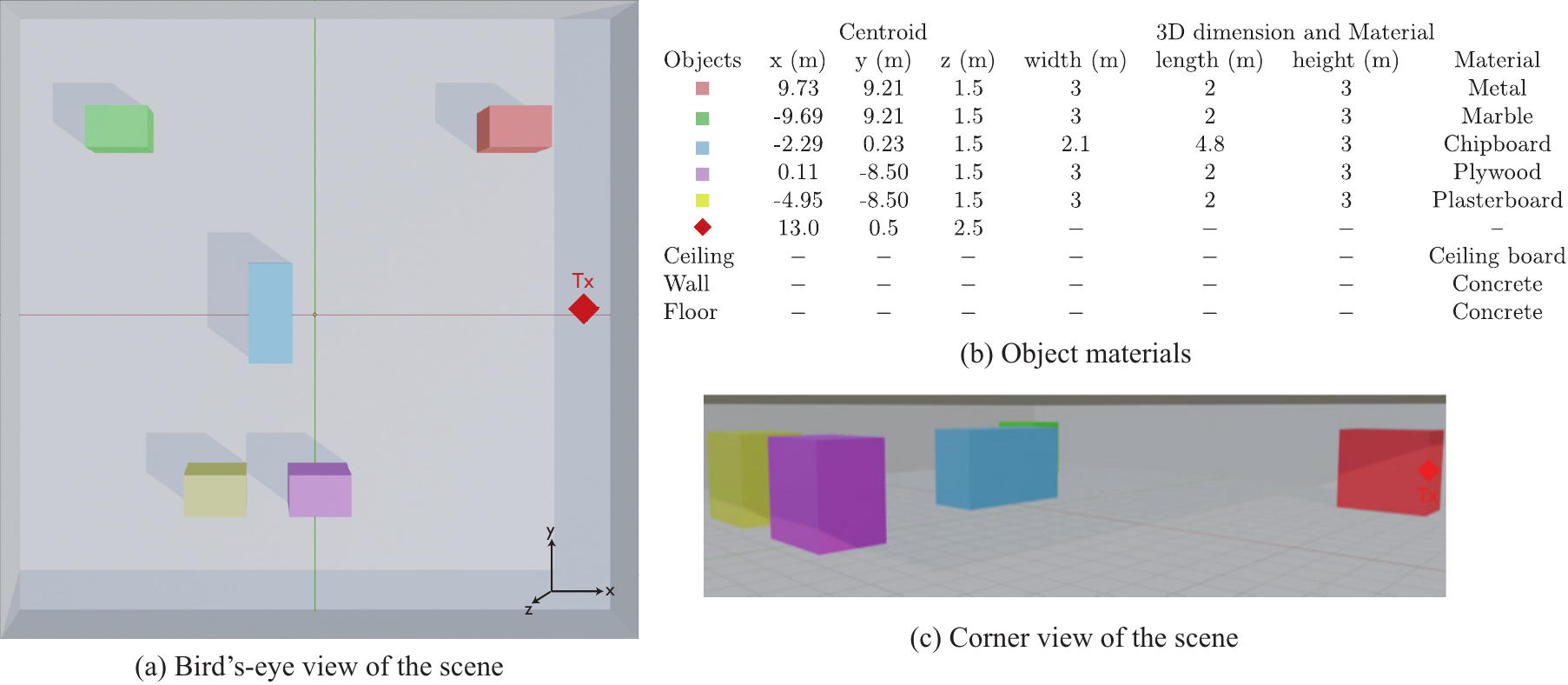}
  \caption{Geometry and material composition of the scene~1 used in the experiments. (a)~Bird's-eye view of the scene layout showing the footprints and positions of all objects. (b)~Material assignment for each object in the scene. (c)~Corner view including the ceiling.}
\label{fig:A2}
\end{figure*}

In our system level evaluation in \nameref{sec:perf}, we have used Sionna \cite{sionna} as a controlled source of supervision to generate ground-truth data because it is explicitly derived from EM propagation theory and follows the long-standing classical physics-based interaction models (e.g., reflection, scattering, deflection etc). One thing worth noting is that strictly speaking, training on any simulator data means the learned neural model approximates that simulator’s input–output mapping. However, our goal is not to claim discovery of new physics, but to show that a scalable neural architecture can recover physically meaningful propagation structure from abstract scene parameters without being given explicit rules. Our neural model is not provided the physics laws used in Sionna and it must infer multi-interaction contributions from the underlying scene parameters.

Also our experiments focus on a single carrier frequency in \nameref{sec:perf}, the framework itself is not band-specific: changing frequency mainly alters the wavelength-dependent propagation/material effects reflected in the supervision. To deploy at another band, we can (i) retrain the same architecture using samples at that carrier, or (ii) fine-tune a model trained at a reference band by updating primarily the propagation components (e.g., decoder/prediction head) while reusing the geometry backbone. A more general option is multi-band training, where we condition the network on an explicit frequency/band embedding so it can share scene features while adapting propagation behavior across bands. We leave this part to future work.

\section{Performance evaluation}\label{sec:perf}
\begin{figure}[!tb]
  \centering
  \subfloat[]{\includegraphics[width=0.48\columnwidth]{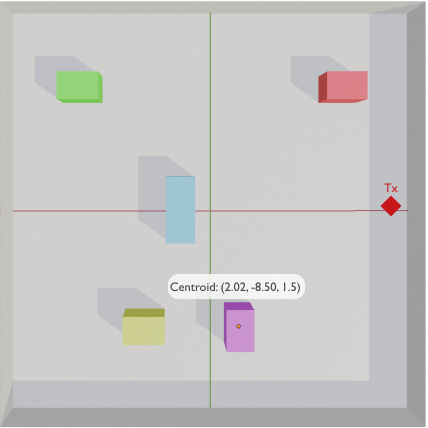}\label{fig:dynamic_scene1}}
  \hfil
  \subfloat[]{\includegraphics[width=0.48\columnwidth]{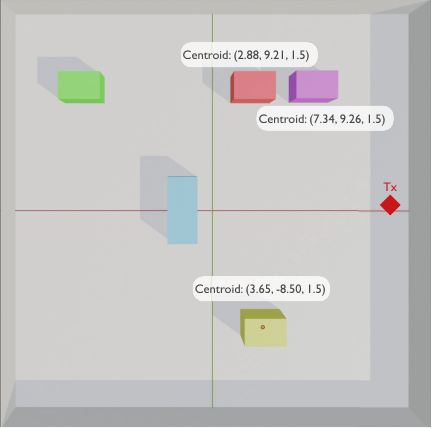}\label{fig:dynamic_scene2}}
  \caption{The two dynamic validation scenes used to evaluate model generalization to object movement. (a)~Dynamic scene~1. (b)~Dynamic scene~2. Each panel shows a top-down view of the scene; objects that have been displaced relative to the reference scene~1 layout are highlighted with their new centroid positions. Neither dynamic scene is included in the training set.}
  \label{fig:A3}
\end{figure}

For performance evaluation, we train the model with 8 different scenes as shown in Fig.~\ref{fig:B2}. For the scene 1 in Fig.~\ref{fig:B2}, we build a 3D model of an indoor scenario using Blender. Fig.~\ref{fig:A2} shows the bird’s eye view of scene 1, which reflects a complex indoor room of size (L/W/H = 30m/30m/4m) with multiple objects: walls, ceiling, floor, and large objects. The scene and the objects are made of different materials with a different EM property. We apply Sionna \cite{sionna} on the scene's 3D model to generate the dataset (i.e., received channel response at given Rx positions) for training and testing, where reflection, deflection, and scattering are \textit{all} enabled. We set the maximum number of interactions between the Tx and Rx to be 3 in the implementation. To evaluate how the model works in dynamic scenarios, we construct 2 additional test scenes. As shown in Fig.~\ref{fig:A3}, in the 2 dynamic scenes, we change the positions/orientations of some existing objects, eventually altering how the radio wave propagates. Before validation, we randomly select 20\% of the data points in each dynamic scene to fine-tune the trained model. We choose the virtual grid size to be $(1.6\,\mathrm{m})^3$. The batch size is 64 and learning rate is 0.0001 for multi-scene training and 0.00005 for fine tuning. In the simulation, we run 100 epochs. For the loss function, we use $\lambda_1$ = $\lambda_2$ = $\lambda_3$ = 1 without specifically optimizing it. In the simulation, we generate 30,000 Rx positions on the 1-meter height plane for each scene. The sample density is very sparse (around 30 points per squared meter) for the phase recovery of channel response as phase varies significantly even with tiny position displacement due to the small wavelength. Given the 3.5 GHz carrier, the radio wavelength is about 8 cm. To fully recover a sine-wave with good phase reconstruction, we typically need 3--4 samples over a full wavelength. This means for each squared-meter space, we will need more than 1,400--2,500 points to do a proper phase recovery. We will use this low density data to evaluate how our model works.

\begin{figure}[!t]
  \centering
  \subfloat[]{\includegraphics[width=0.85\columnwidth]{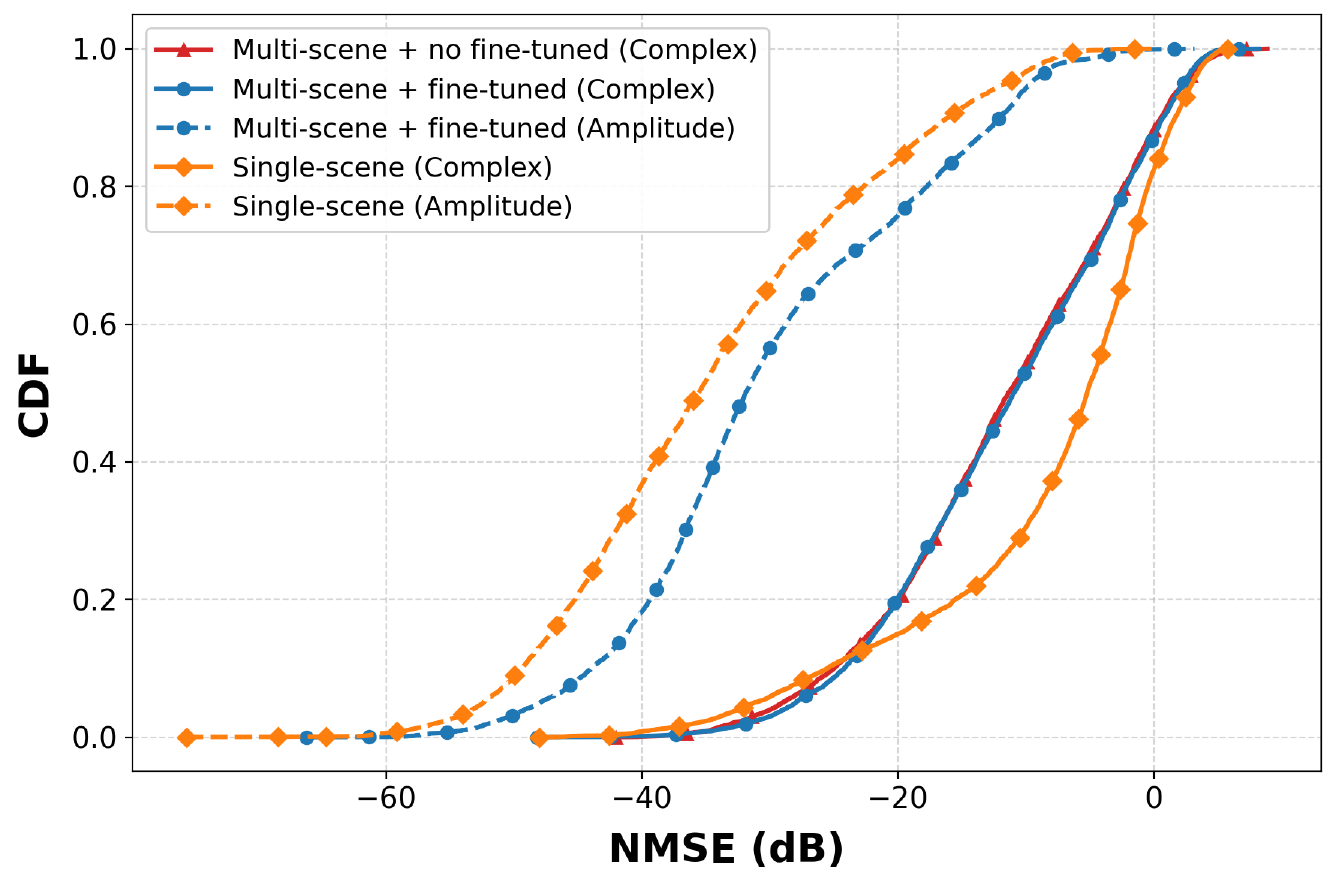}\label{fig:complex_magnitude_1}}
  \\
  \subfloat[]{\includegraphics[width=0.85\columnwidth]{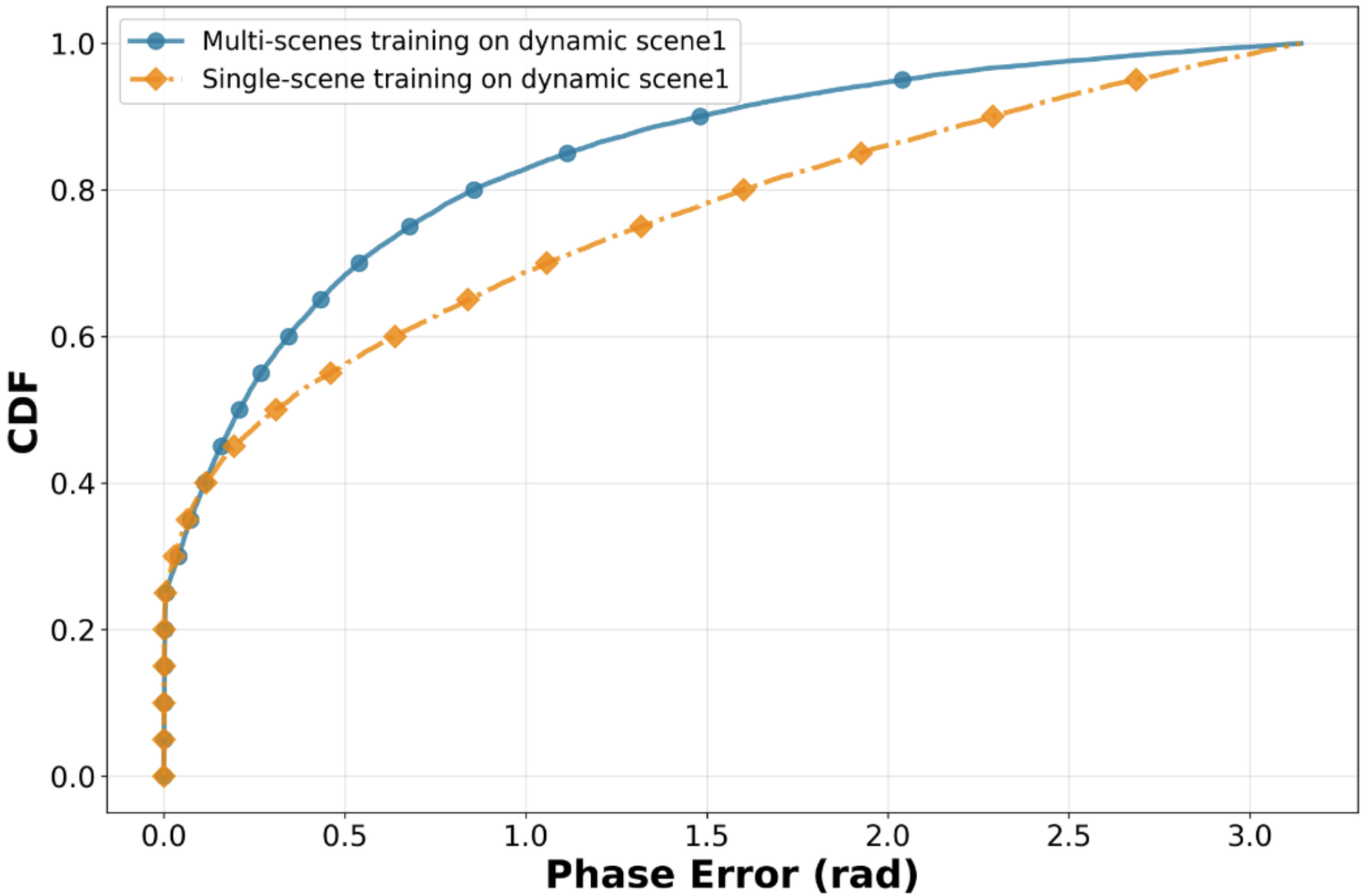}\label{fig:phase_1}}
  \caption{Prediction accuracy of the proposed model on dynamic scene~1. (a)~Cumulative distribution functions (CDFs) of the normalized mean-squared error (NMSE), in decibels, of the predicted complex channel and amplitude-only channel under three training settings: multi-scene training (eight training scenes) with fine-tuning, multi-scene training without fine-tuning, and single-scene training on dynamic scene~1 only. (b)~CDF of the phase error, in radians, of the predicted complex channel under the same training settings. In panel~(a), multi-scene training without fine-tuning (complex channel) is drawn as a red solid line with triangle markers; multi-scene training with fine-tuning is drawn in blue with circle markers (solid line for the complex channel, dashed line for the amplitude-only channel); and single-scene training is drawn in orange with diamond markers (solid line for the complex channel, dashed line for the amplitude-only channel). In panel~(b), multi-scene training is a blue solid line with circle markers and single-scene training is an orange dash-dot line with diamond markers.}
  \label{fig:X1}
\end{figure}

\begin{figure}[!t]
  \centering
  \includegraphics[width=0.8\columnwidth]{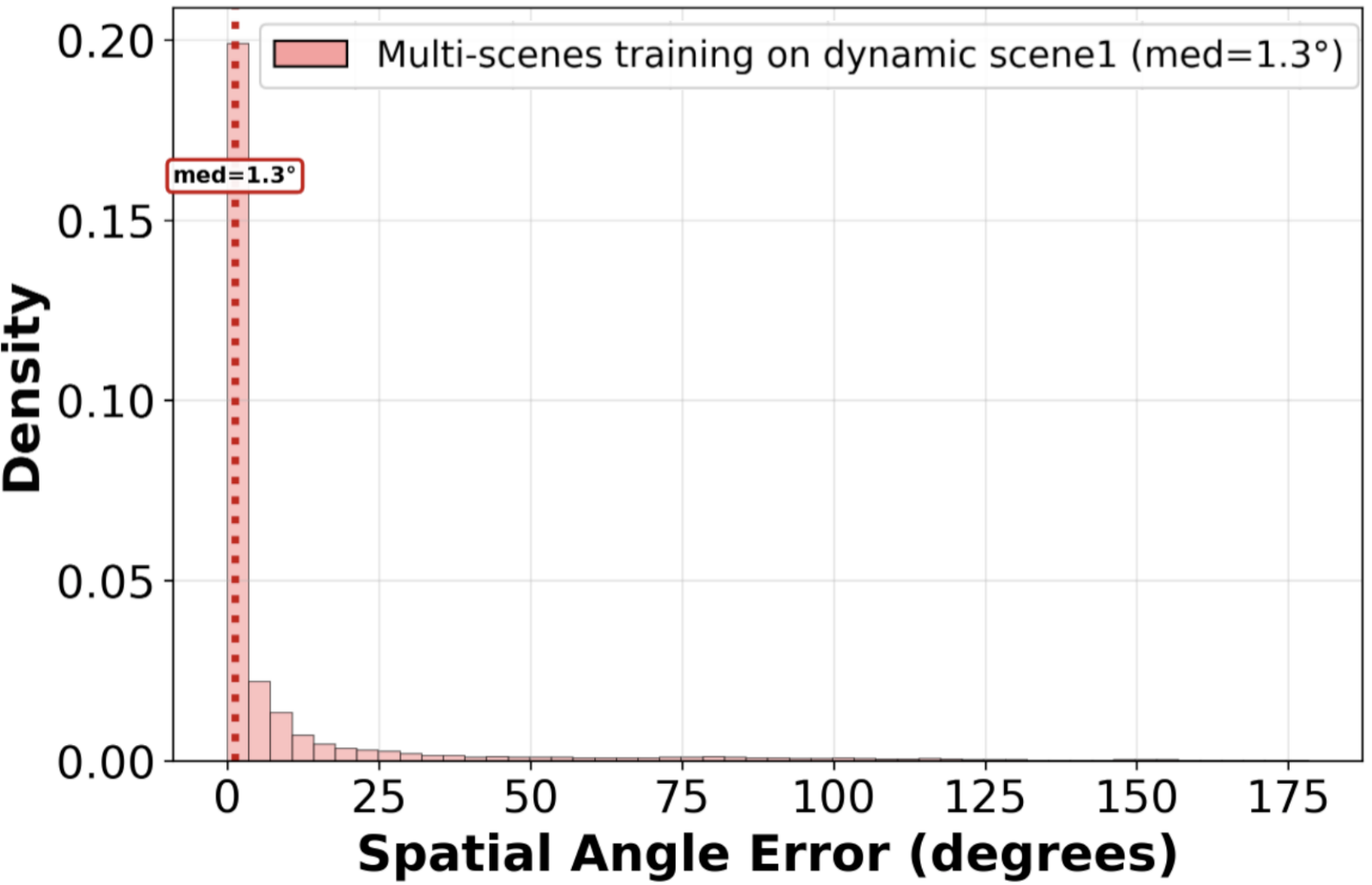}
  \caption{Spatial angular error of estimated angle-of-arrival (AoA) on dynamic scene~1. Each predicted direction is expressed as a unit vector $\mathbf{v} = [\cos\theta\cos\phi,\ \cos\theta\sin\phi,\ \sin\theta]^{\mathsf{T}}$, where $\phi$ is the azimuth angle and $\theta$ is the elevation angle. The three-dimensional angular distance between the predicted direction $\mathbf{v}_{\text{pred}}$ and the ground-truth direction $\mathbf{v}_{\text{gt}}$ is computed as $\arccos(\mathbf{v}_{\text{pred}} \cdot \mathbf{v}_{\text{gt}})$. The error distribution is shown as a histogram with light-red bars, and the red dotted vertical line marks the median error (med~$=1.3^\circ$).}
  \label{fig:X2}
\end{figure}

\begin{figure}[!t]
  \centering
  \subfloat[]{\includegraphics[width=0.85\columnwidth]{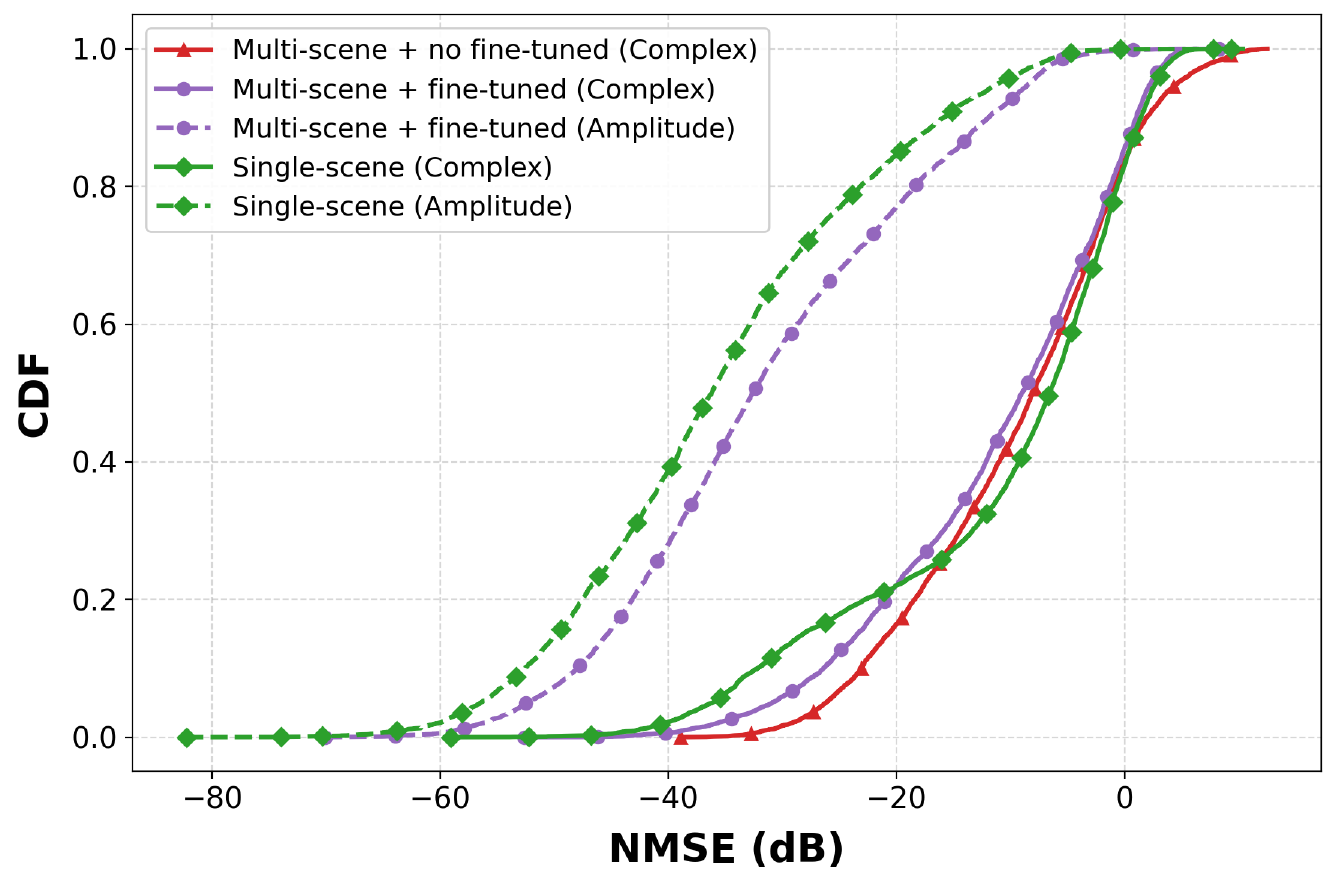}\label{fig:complex_magnitude_2}}
  \\
  \subfloat[]{\includegraphics[width=0.85\columnwidth]{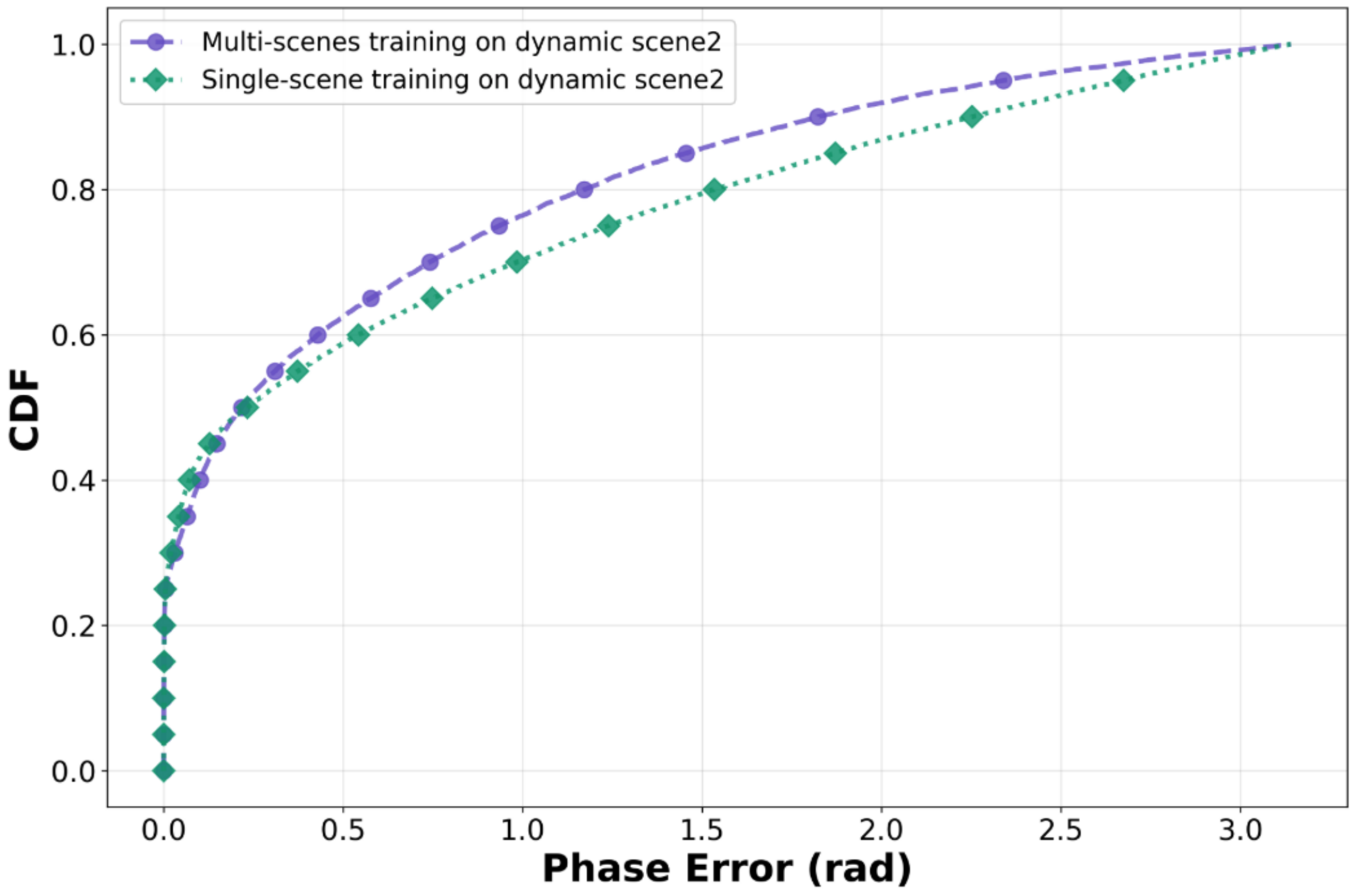}\label{fig:phase_2}}
  \caption{Prediction accuracy of the proposed model on dynamic scene~2. (a)~Cumulative distribution functions (CDFs) of the normalized mean-squared error (NMSE), in decibels, of the predicted complex channel and amplitude-only channel under three training settings: multi-scene training (eight training scenes) with fine-tuning, multi-scene training without fine-tuning, and single-scene training on dynamic scene~2 only. (b)~CDF of the phase error, in radians, of the predicted complex channel under the same training settings. In panel~(a), multi-scene training without fine-tuning (complex channel) is drawn as a red solid line with triangle markers; multi-scene training with fine-tuning is drawn in purple with circle markers (solid line for the complex channel, dashed line for the amplitude-only channel); and single-scene training is drawn in green with diamond markers (solid line for the complex channel, dashed line for the amplitude-only channel). In panel~(b), multi-scene training is a purple dashed line with circle markers and single-scene training is a green dotted line with diamond markers.}
  \label{fig:X3}
\end{figure}

\begin{figure}[!t]
  \centering
  \includegraphics[width=0.8\columnwidth]{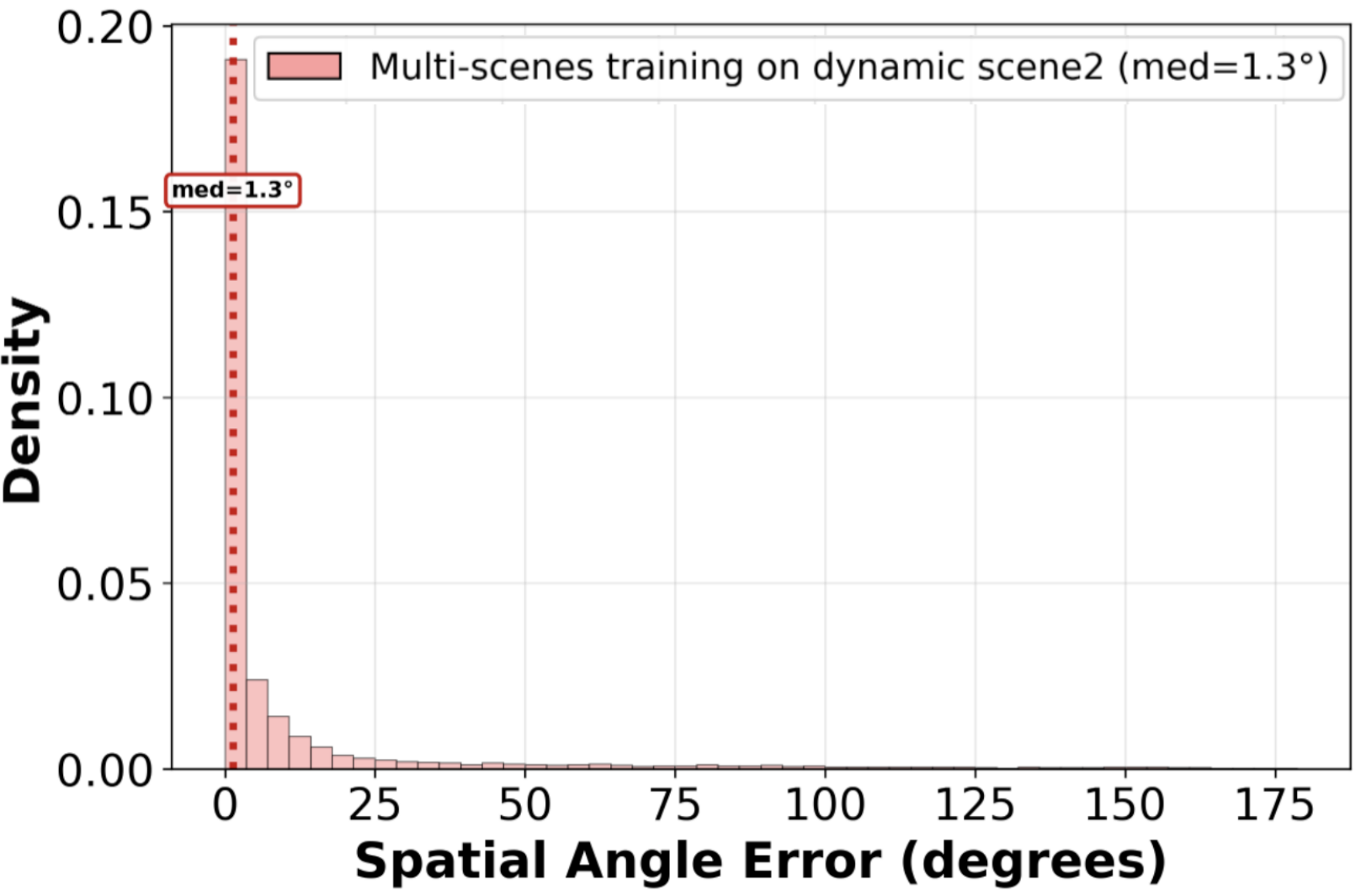}
  \caption{Spatial angular error of estimated angle-of-arrival (AoA) on dynamic scene~2. Each predicted direction is expressed as a unit vector $\mathbf{v} = [\cos\theta\cos\phi,\ \cos\theta\sin\phi,\ \sin\theta]^{\mathsf{T}}$, where $\phi$ is the azimuth angle and $\theta$ is the elevation angle. The three-dimensional angular distance between the predicted direction $\mathbf{v}_{\text{pred}}$ and the ground-truth direction $\mathbf{v}_{\text{gt}}$ is computed as $\arccos(\mathbf{v}_{\text{pred}} \cdot \mathbf{v}_{\text{gt}})$. The error distribution is shown as a histogram with light-red bars, and the red dotted vertical line marks the median error (med~$=1.3^\circ$).}
  \label{fig:X4}
\end{figure}

In Fig.~\ref{fig:X1} -~\ref{fig:X4}, we show the performance for these two validation scenes. For validation scene 1, in Fig.~\ref{fig:X1} (a), we can see the model predicts the amplitude very well and about 80\% of the Rx positions showing better than -20 dB NMSE; and when it goes to complex channel response, it is not as good as amplitude since the sampling density is very sparse for phase learning. However, the model still achieves very decent performance and about 60\% of the Rx positions showing better than -10 dB NMSE; in Fig.~\ref{fig:X1} (b), the phase estimate of the complex channel is also decent and about 70\% of the Rx positions showing smaller than 0.5 radian error. That means the model actually learns the physics to achieve this level of accuracy. On the other hand, Fig.~\ref{fig:X2} shows the angular estimate error for the 3 AoAs, and the median error is very small (1.3 degree) and the error distribution is excellent with small tail. For validation scene 2, Fig.~\ref{fig:X3} and ~\ref{fig:X4} show similar observations.

One thing worth noting is our model is trained on 8 scenes and then fine-tuned using 20\% of samples from the validation scene, before being evaluated. This reflects a common transfer-learning setting in which a pretrained model provides a strong prior and is rapidly calibrated to a new environment using limited data. Usually, a communication system deployment in a new environment can quickly accumulate a small amount of labeled crowd-sourced channel samples for this purpose, so the fine-tuning is modeling a realistic “bootstrapping/calibration” phase. To have a deeper evaluation, in Fig.~\ref{fig:X1} (a) and Fig.~\ref{fig:X3} (a), for complex channel estimate, we also evaluate the model performance without fine-tuning. As we can see, the performance gap is only marginally lower. This inconsequential gap reveals that our approach does generalization well and of course, with fine-tune, performance can be further improved.

\begin{figure}[!t]
  \centering
  \includegraphics[width=0.8\columnwidth]{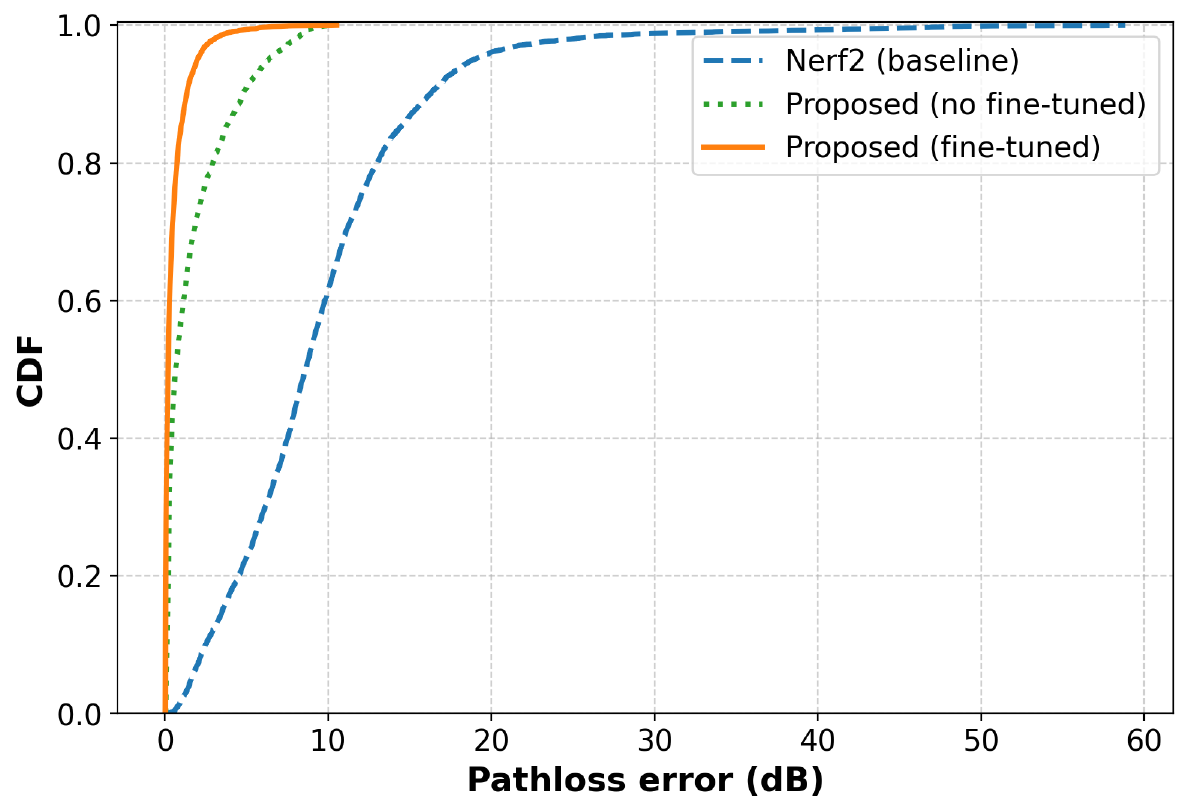}
  \caption{Pathloss prediction error on dynamic scene~2, comparing the proposed model against the NeRF2. Error is expressed as the mean absolute error (MAE), in decibels, between the predicted and ground-truth pathloss across all evaluated receiver (Rx) positions. The three curves correspond to the NeRF2 baseline (blue dashed line), the proposed model without fine-tuning (green dotted line), and the proposed model with fine-tuning (orange solid line).}
  \label{fig:pathloss_comparison}
\end{figure}

\begin{figure}[!t]
  \centering
  \includegraphics[width=0.8\columnwidth]{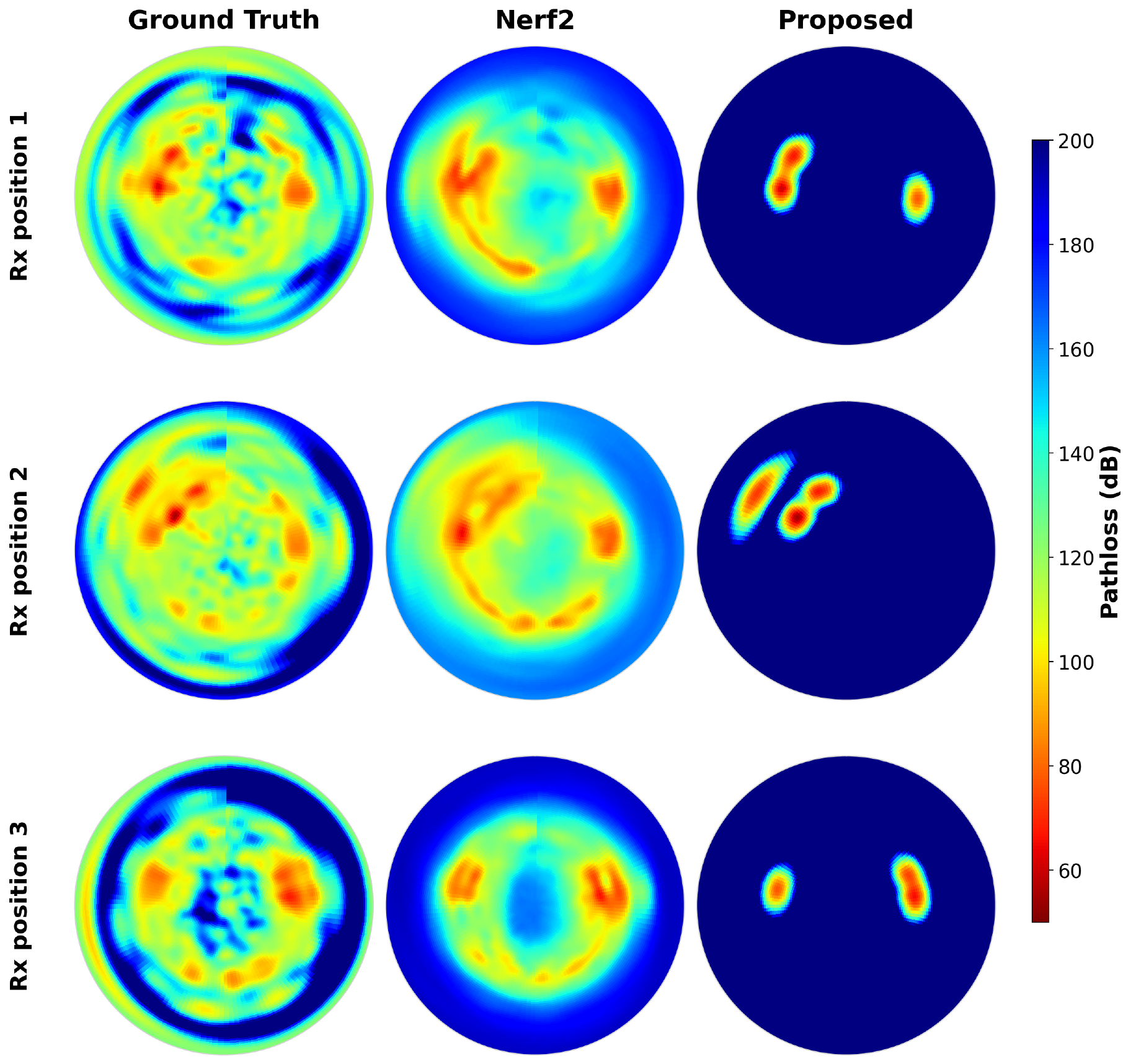}
  \caption{Comparison of predicted and ground-truth spatial spectra at three selected receiver (Rx) positions on dynamic scene~2. Each row corresponds to one Rx position; columns show the ground-truth spatial spectrum produced by Sionna ray tracing, the spectrum predicted by the NeRF2 baseline, and the spectrum predicted by the proposed model. Each spectrum is plotted in polar form (azimuth versus elevation), with color intensity representing the spectrum magnitude at each angular direction.}
  \label{fig:polar_heatmap}
\end{figure}

To further illustrate the insights, we compare the 8-scene trained model with single-scene training, where we use the same 30,000 data points generated in each validation scene (80\% for training and 20\% for validation). For validation scene 1, Fig.~\ref{fig:X1} shows for both the complex channel and phase estimates, the multi-scene training performs much better than the simple single scene overfitting. The reason is the model can learn the essential scene parameters from multiple dynamic scenes and understands ``some'' physics to derive more accurately the phase estimates given the very sparse data set. The only exception is the amplitude estimate where the single scene shows slightly better results. This is easy to understand since the amplitude is a much simpler metric, in this low density data scenario, overfitting may do better than multi-scene training unless we use significant large number of dynamic scenes for multi-scene training. For validation scene 2, Fig.~\ref{fig:X3} shows similar trend but we can see the gap of the gains is narrower due to larger scene changes. It becomes clear that even with very sparse data samples, the model learns how to approximate the propagation behaviors (i.e., EM physics) based on the scene's latent representation. It is worth noting that we just use 8 scenes to do the training to show the methodology in this paper and better performance can be expected if we significantly increase the number of dynamic scenes in the training stage.

\begin{figure*}[!t]
  \centering
  \subfloat[]{\includegraphics[width=0.35\textwidth]{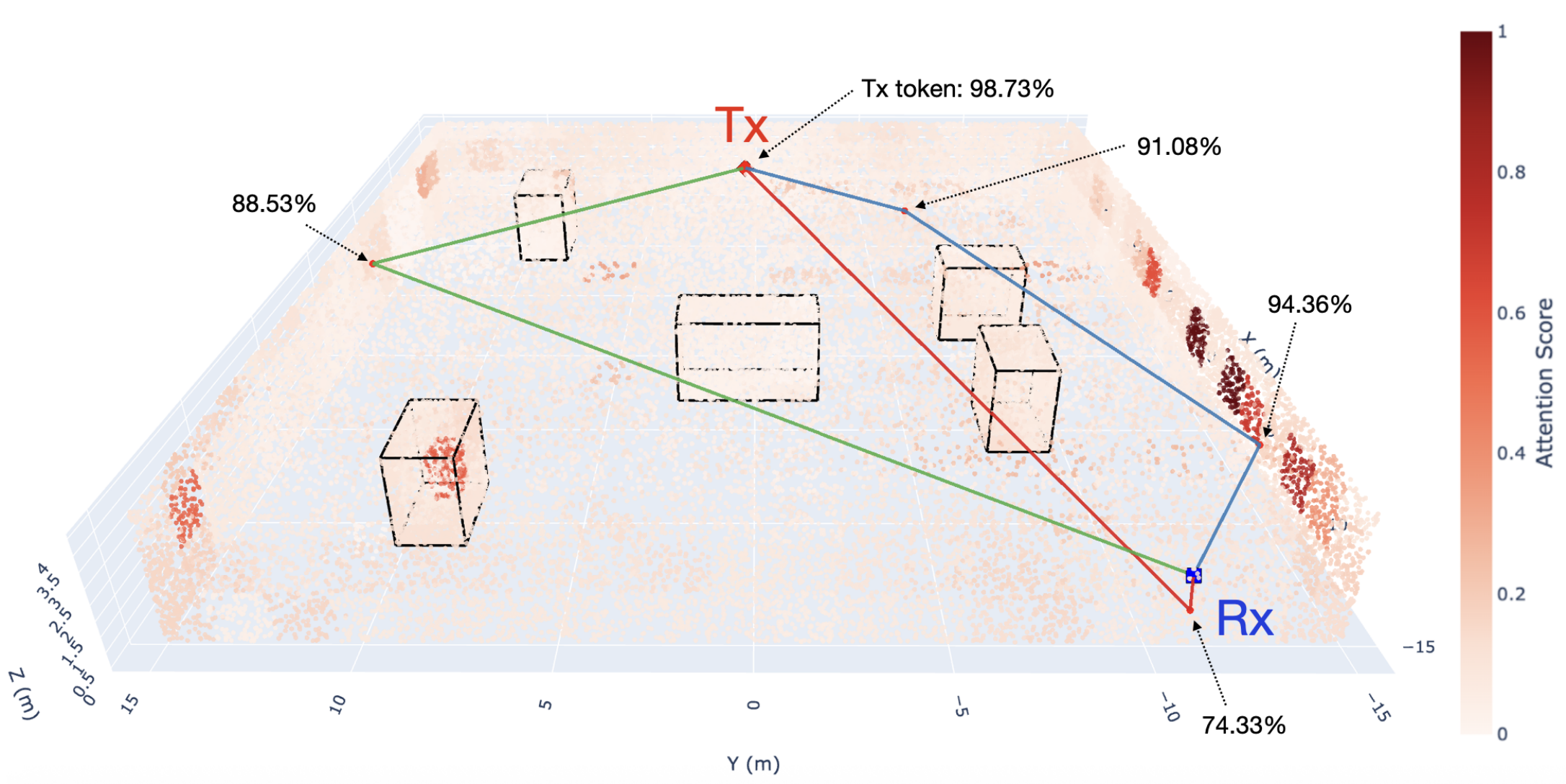}\label{fig:Y1}}
  \hfil
  \subfloat[]{\includegraphics[width=0.35\textwidth]{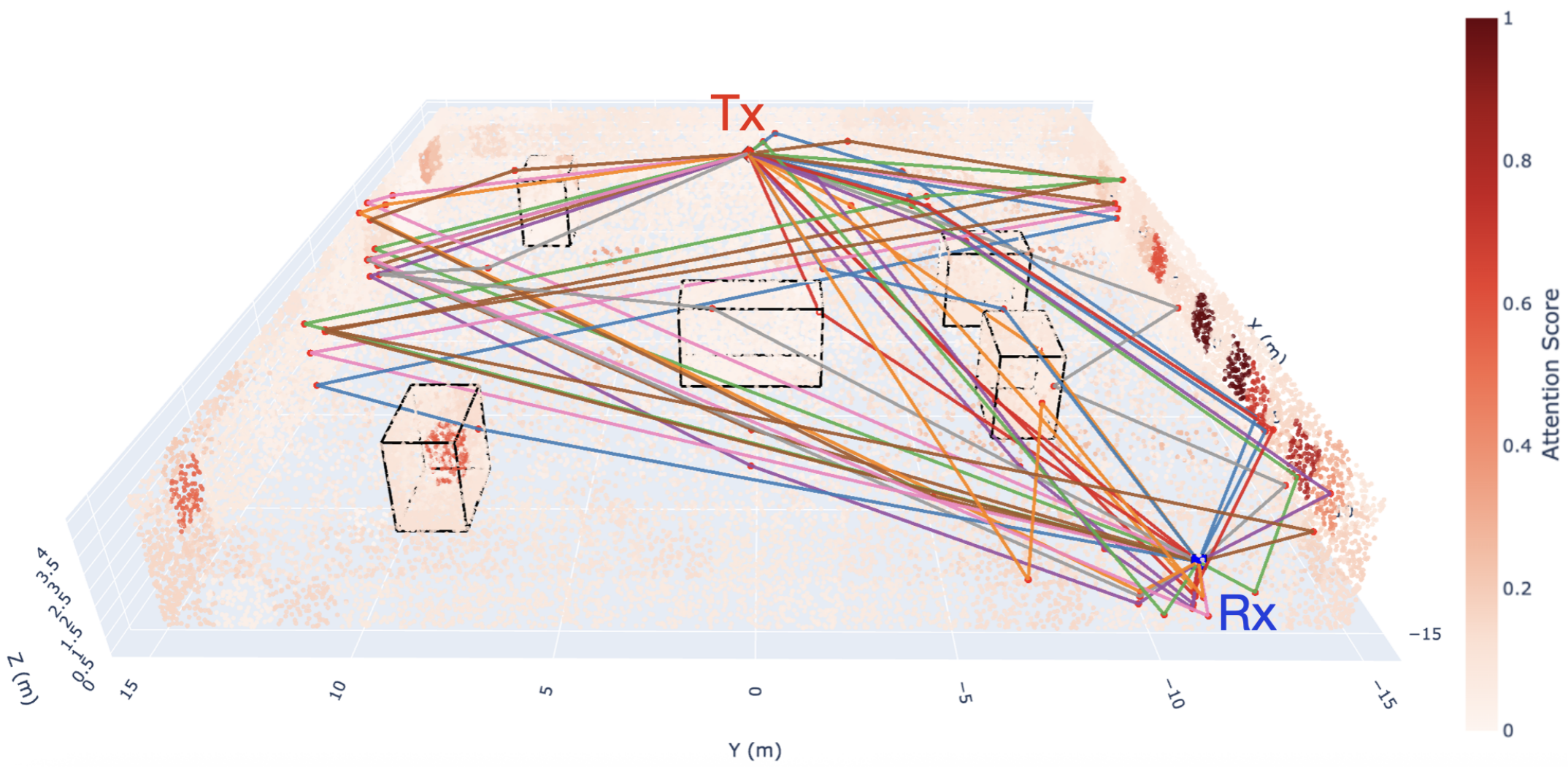}\label{fig:Y3}}
  \caption{Attention heatmap of the proposed model compared with ground-truth ray propagation at one selected receiver (Rx) position in scene~1. Each panel overlays the learned attention weights of the $K+2$ scene tokens onto the scene geometry, with some tokens annotated by the percentile of its attention value among all tokens (higher percentile indicates greater attention from this Rx query). Ground-truth ray paths obtained from Sionna ray tracing are drawn for reference. The attention scores are identical in (a) and (b); only the number of ground-truth paths overlaid differs. (a)~Ground-truth ray propagation showing the three strongest paths between the transmitter (Tx) and Rx. (b)~Ground-truth ray propagation showing the thirty strongest paths.}
\label{fig:Y1&Y3}
\end{figure*}

\begin{figure*}[!t]
  \centering
  \subfloat[]{\includegraphics[width=0.30\textwidth]{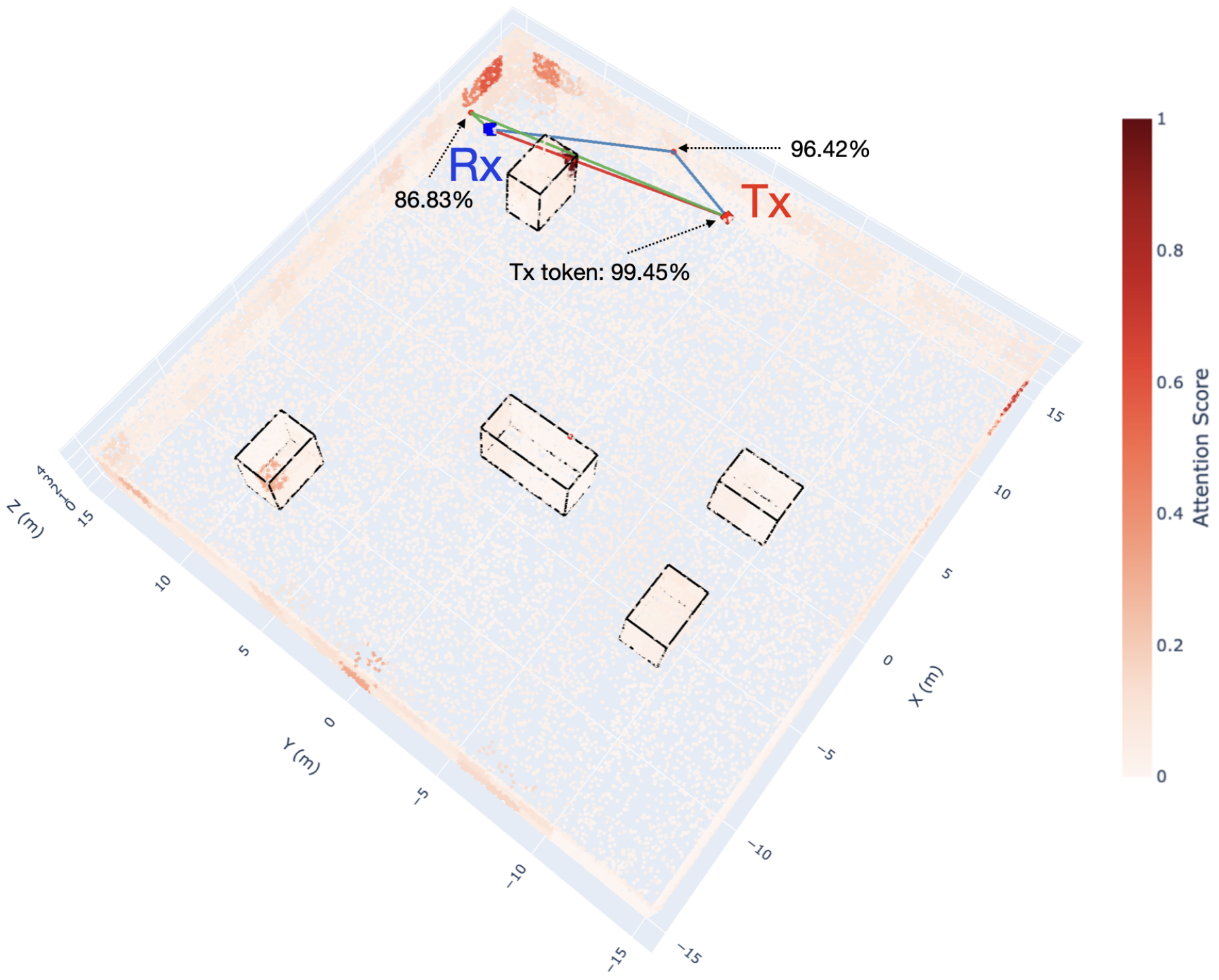}\label{fig:Y2}}
  \hfil
  \subfloat[]{\includegraphics[width=0.30\textwidth]{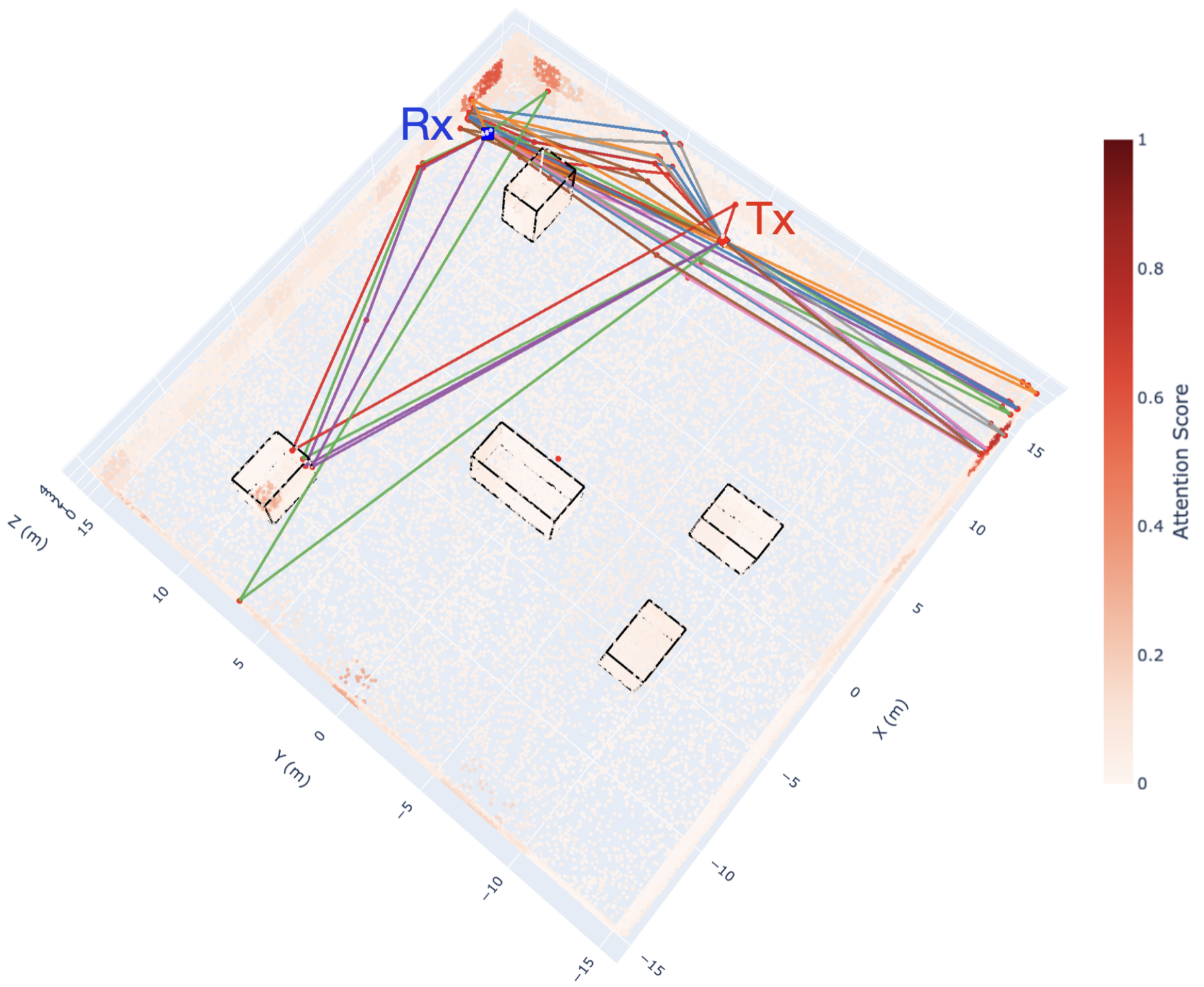}\label{fig:Y4}}
  \caption{Attention heatmap of the proposed model compared with ground-truth ray propagation at a second selected receiver (Rx) position in scene~1, complementing Figure~\ref{fig:Y1&Y3}. (a)~Ground-truth ray propagation showing the three strongest paths between the transmitter (Tx) and Rx. (b)~Ground-truth ray propagation showing the thirty strongest paths.}\label{fig:Y2&Y4}
\end{figure*}

Now, we briefly compare our model performance with NeRF2 \cite{zhao2023nerf2}. NeRF2 is a neural radiance field-based method for spatial spectrum synthesis. To match our experimental setup, we modify its implementation to predict spatial spectra at each spatial bin where $10^\circ$ resolution is applied in both azimuth and elevation angles. This $10^\circ$ resolution is chosen such that the inference time per Rx position is similar in both setups. We choose validation scene 2 for this comparison. In Fig.~\ref{fig:pathloss_comparison}, we compare the predicted pathloss in terms of mean absolute error (MAE), as we can see our model outperforms NeRF2 significantly. This is not a surprise since NeRF2 is a pure data-driven regression model that overfits a given scene and in essence it does not have capability to generalize. In Fig.~\ref{fig:polar_heatmap}, we also show a comparison of spatial spectrum synthesis results at 3 RX positions in the test scene. Visually, our model produces spatial spectra that closely match the ground truth in the strongest 3 AoA locations, accurately capturing both dominant propagation paths and the significant fine-grained multipath structure. In contrast, NeRF2 captures the general pattern but exhibits noticeable discrepancies in detailed structure, particularly in regions with complex multipath interference.

To go one step deeper on how our model works, let's look at the attention map of the $K+2$ tokens for validation scene 1. In Fig.~\ref{fig:Y1&Y3}, we compare the attention heatmap of a given Rx position and the ground-truth ray propagation paths obtained from Sionna \cite{sionna} ray tracing. Fig.~\ref{fig:Y1&Y3}(a) shows the 3 strongest paths between Tx and Rx, and where the 3 multi-paths interact with the scene surfaces. From the figure, we can see both the Tx token and those tokens close to the GT path interaction spots are usually with high attention scores (the number beside the token is the percentile of its attention value among all tokens - the higher the better) - this aligns with the physics. However, we also see there are many spots in the scene with high attention scores but they are not the interaction spots for the 3 strongest paths. So, in Fig.~\ref{fig:Y1&Y3}(b), we increase the GT ray tracing paths to 30, now we can see many of those high attention tokens are closely aligned with GT ray interaction spots when visualizing more GT paths. The same phenomena can also be observed in Fig.~\ref{fig:Y2&Y4}(a) and Fig.~\ref{fig:Y2&Y4}(b) for another Rx point. This observation further indicates the model capability of learning the propagation physics! Of course, in Fig.~\ref{fig:Y1&Y3}(b), we also observe several high-attention spots are not aligned with the GT ray tracing interaction (i.e., left and right walls), this is due to two possible reasons. First, when we further increase the number of rays beyond 30, some spots are aligned; second, our training only uses 8 dynamic scenes, by increasing this number to more than 100+ scenes will improve generalization performance further under standard data-scaling and domain-randomization practice, and often yields more stable attention patterns as commonly seen in AI practice, therefore a closer alignment is expected between attention hotspots and ray-tracing interactions. 

\section{Conclusion}
In this work, we have presented a physics-based framework for constructing wireless digital twins, rooted in Maxwell’s equations and leveraging modern deep learning methodologies. By highlighting the unique capabilities of future-generation wireless systems - including access to rich scene geometry, real-time 6DoF positioning, and large-scale crowd-sourced channel samples - we demonstrated how these advances enable robust digital twin modeling. We introduced a flexible and abstract representation using point cloud embeddings and attention mechanisms for scalable learning. The method achieves high-quality electromagnetic field reconstruction and generalizes well to dynamic environments, even with sparse measurement data and dynamic changes. These results pave the way for practical deployment of wireless digital twins, with broad applications in network planning, optimization, and real-time system operation, ultimately advancing the capabilities of next-generation wireless communication systems.

\FloatBarrier
\bibliographystyle{IEEEtran}

\begin{thebibliography}{10}
  \providecommand{\url}[1]{#1}
  \csname url@samestyle\endcsname
  \providecommand{\newblock}{\relax}
  \providecommand{\bibinfo}[2]{#2}
  \providecommand{\BIBentrySTDinterwordspacing}{\spaceskip=0pt\relax}
  \providecommand{\BIBentryALTinterwordstretchfactor}{4}
  \providecommand{\BIBentryALTinterwordspacing}{\spaceskip=\fontdimen2\font plus
  \BIBentryALTinterwordstretchfactor\fontdimen3\font minus
    \fontdimen4\font\relax}
  \providecommand{\BIBforeignlanguage}[2]{{%
  \expandafter\ifx\csname l@#1\endcsname\relax
  \typeout{** WARNING: IEEEtran.bst: No hyphenation pattern has been}%
  \typeout{** loaded for the language `#1'. Using the pattern for}%
  \typeout{** the default language instead.}%
  \else
  \language=\csname l@#1\endcsname
  \fi
  #2}}
  \providecommand{\BIBdecl}{\relax}
  \BIBdecl
  
  \bibitem{Alkhateeb2023b}
  A.~Alkhateeb, S.~Jiang, and G.~Charan, ``Real-time digital twins: Vision and
    research directions for {6G} and beyond,'' \emph{IEEE Communications
    Magazine}, vol.~61, no.~11, pp. 128--134, 2023.
  
  \bibitem{Khan2022}
  L.~U. Khan, Z.~Han, W.~Saad, E.~Hossain, M.~Guizani, and C.~S. Hong, ``Digital
    twin of wireless systems: Overview, taxonomy, challenges, and
    opportunities,'' \emph{IEEE Communications Surveys \& Tutorials}, vol.~24,
    no.~4, pp. 2230--2254, 2022.
  
  \bibitem{Jiang2023c}
  S.~Jiang and A.~Alkhateeb, ``Digital twin based beam prediction: Can we train
    in the digital world and deploy in reality?'' in \emph{2023 IEEE
    International Conference on Communications Workshops (ICC Workshops)}, 2023,
    pp. 36--41.
  
  \bibitem{Luo2025b}
  H.~Luo, S.~Jiang, S.~R. Khosravirad, and A.~Alkhateeb, ``Digital twin aided
    massive {MIMO} {CSI} feedback: Exploring the impact of twinning fidelity,''
    \emph{arXiv preprint arXiv:2509.25793}, 2025.
  
  \bibitem{Morais2024a}
  J.~Morais and A.~Alkhateeb, ``Localization in digital twin {MIMO} networks: A
    case for massive fingerprinting,'' in \emph{2024 IEEE International
    Conference on Communications Workshops (ICC Workshops)}, 2024, pp. 276--281.
  
  \bibitem{Luo2024b}
  H.~Luo and A.~Alkhateeb, ``Digital twin aided compressive sensing: Enabling
    site-specific {MIMO} hybrid precoding,'' in \emph{2024 58th Asilomar Conference
    on Signals, Systems, and Computers}, 2024, pp. 17--21.
  
  \bibitem{Alikhani2024d}
  S.~Alikhani and A.~Alkhateeb, ``Digital twin for spectrum sharing and
    coexistence: Coordinating the uncoordinated,'' in \emph{2024 IEEE 25th
    International Workshop on Signal Processing Advances in Wireless
    Communications (SPAWC)}, 2024, pp. 796--800.
  
  \bibitem{xiao2022cgrbfnet}
  Z.~Xiao, Z.~Zhang, C.~Huang, X.~Chen, C.~Zhong, and M.~Debbah, ``{C-GRBFNet}: A
    physics-inspired generative deep neural network for channel representation
    and prediction,'' \emph{IEEE Journal on Selected Areas in Communications},
    vol.~40, no.~8, pp. 2282--2299, 2022.
  
  \bibitem{Raypronet}
  G.~Cao and Z.~Peng, ``{RayProNet}: A neural point field framework for radio
    propagation modeling in {3D} environments,'' \emph{IEEE Journal on Multiscale
    and Multiphysics Computational Techniques}, vol.~9, pp. 330--340, 2024.
  
  \bibitem{zhao2023nerf2}
  X.~Zhao, Z.~An, Q.~Pan, and L.~Yang, ``{NeRF2}: Neural radio-frequency radiance
    fields,'' in \emph{Proceedings of the ACM MobiCom}, 2023, pp. 1--15.
  
  \bibitem{orekondy2023winert}
  \BIBentryALTinterwordspacing
  T.~Orekondy, K.~Pratik, S.~Kadambi, H.~Ye, J.~Soriaga, and A.~Behboodi,
    ``{WiNeRT}: Towards neural ray tracing for wireless channel modelling and
    differentiable simulations,'' in \emph{International Conference on Learning
    Representations (ICLR)}, 2023, poster. [Online]. Available:
    \url{https://openreview.net/forum?id=tPKKXeW33YU}
  \BIBentrySTDinterwordspacing
  
  \bibitem{hoydis2024learning}
  \BIBentryALTinterwordspacing
  J.~Hoydis, F.~A{\"i}t~Aoudia, S.~Cammerer, F.~Euchner, M.~Nimier-David, S.~ten
    Brink, and A.~Keller, ``Learning radio environments by differentiable ray
    tracing,'' \emph{IEEE Transactions on Machine Learning in Communications and
    Networking}, vol.~2, pp. 1527--1539, 2024. [Online]. Available:
    \url{https://arxiv.org/abs/2311.18558}
  \BIBentrySTDinterwordspacing
  
  \bibitem{jackson1998classical}
  J.~D. Jackson, \emph{Classical Electrodynamics}, 3rd~ed.\hskip 1em plus 0.5em
    minus 0.4em\relax New York: Wiley, 1998.
  
  \bibitem{arfken2013mathematical}
  G.~B. Arfken, H.~J. Weber, and F.~E. Harris, \emph{Mathematical Methods for
    Physicists}, 7th~ed.\hskip 1em plus 0.5em minus 0.4em\relax Boston: Academic
    Press, 2013.
  
  \bibitem{shuaifeng}
  S.~Jiang, Q.~Qu, X.~Pan, A.~K. Agrawal, R.~Newcombe, and A.~Alkhateeb,
    ``Learnable wireless digital twins: Reconstructing electromagnetic field with
    neural representations,'' \emph{IEEE Open Journal of the Communications
    Society}, vol.~6, pp. 1568--1590, 2025.
  
  \bibitem{voxelnet}
  Y.~Zhou and O.~Tuzel, ``{VoxelNet}: End-to-end learning for point cloud based {3D}
    object detection,'' in \emph{2018 IEEE/CVF Conference on Computer Vision and
    Pattern Recognition}, 2018, pp. 4490--4499.
  
  \bibitem{pointnet++}
  C.~R. Qi, L.~Yi, H.~Su, and L.~J. Guibas, ``{PointNet++}: Deep hierarchical
    feature learning on point sets in a metric space,'' \emph{arXiv preprint
    arXiv:1706.02413}, 2017.
  
  \bibitem{wu2024ptv3}
  X.~Wu, L.~Jiang, P.-S. Wang, Z.~Liu, X.~Liu, Y.~Qiao, W.~Ouyang, T.~He, and
    H.~Zhao, ``{Point Transformer V3}: Simpler, faster, stronger,'' in \emph{CVPR},
    2024.
  
  \bibitem{sionna}
  J.~Hoydis, S.~Cammerer, F.~{Ait Aoudia}, A.~Vem, N.~Binder, G.~Marcus, and
    A.~Keller, ``Sionna: An open-source library for next-generation physical
    layer research,'' \emph{arXiv preprint}, Mar. 2022.
  
  \end{thebibliography}

\end{document}